\documentclass[11pt,a4paper]{article}

\usepackage[margin=2.3cm]{geometry}

\usepackage{amsmath}
\usepackage{amssymb}
\usepackage{bm}
\usepackage{cancel}
\usepackage[normalem]{ulem}

\usepackage{graphicx}
\usepackage{subcaption}
\usepackage{placeins}

\usepackage{xcolor}

\usepackage[
    colorlinks=true,
    linkcolor=blue,
    citecolor=blue,
    urlcolor=blue
]{hyperref}

\usepackage{microtype}

\usepackage{authblk}
\usepackage{fancyhdr}

\definecolor{DarkBlue}{rgb}{0,0,0.7}
\definecolor{DarkRed}{rgb}{0.65,0,0}
\definecolor{DarkGreen}{rgb}{0,0.45,0.0} 

\newcommand{\repnuma}{NU-QG-30}

\fancypagestyle{titlepage}{%
  \fancyhf{}
  \fancyhead[R]{%
    \repnuma\\
  }
  
}

\title{Quasinormal Modes from Local Geometry\\
around an Unstable Circular Photon Orbit
}

\author[a]{Ariadna Uxue Palomino Ylla\footnote{palomino.ylla.ariadna.uxue.e8@s.mail.nagoya-u.ac.jp}}
\author[a]{Daichi Takagi}
\author[a,b]{Chul-Moon Yoo}
\author[a,b]{Akihiro Ishibashi}

\affil[a]{Graduate School of Science,
Nagoya University, Nagoya 464-8602, Japan}
\affil[b]{Kobayashi-Maskawa Institute for the Origin of Particles and the Universe (KMI), \protect\\ 
Nagoya University, Nagoya 464-8602, Japan}
\date{}

\begin{document}

\maketitle

\thispagestyle{titlepage}
%
%
\begin{abstract}

It is well known that, in the eikonal limit, quasinormal modes of static, spherically symmetric black holes are closely related to unstable circular null geodesics. Building on the Penrose limit, we generalise this correspondence by formulating it locally around an equatorial unstable circular null orbit in a stationary axisymmetric rotating spacetime.
The Penrose limit reduces the geometry near the reference orbit to a plane wave whose transverse matrix determines an unstable Lyapunov scale and a stable transverse oscillation frequency.
These quantities, together with the orbital angular velocity, determine the near--equatorial eikonal quasinormal mode spectrum.
In our generalisation, we do not assume global separability of the Hamilton--Jacobi equation for null geodesics, global separability of the relevant field equation, or complete integrability of the background null-geodesic dynamics.
For non-vacuum geometries, we show that the difference between the
squared unstable and stable transverse scales is fixed by the null projection of the effective stress-energy tensor along the circular null orbit. 
We verify the construction in Kerr, where it reproduces the known Penrose-limit result, and further test its applicability in several non-vacuum rotating black-hole geometries.
\end{abstract}

\section{Introduction}
\label{sec:introduction}

Einstein's theory of general relativity provides an elegant description of gravity in terms of the dynamics of spacetime. Among its most remarkable predictions is the existence of black holes, 
which are now firmly established as central objects in modern astrophysics.
In recent years, our ability to probe their properties has increased dramatically, particularly with the advent of gravitational-wave astronomy. Gravitational waves, predicted as a consequence of general relativity as propagating perturbations of spacetime generated by accelerating masses, were directly detected for the first time by the LIGO through
the observation of GW150914, a signal produced by the coalescence of two black holes \cite{Abbott2016}.

Following the discovery of the first black hole solutions, questions arose concerning the stability of these solutions
when perturbed \cite{ReggeWheeler1957}. Subsequent investigations revealed its characteristic damped oscillatory response, now understood in terms of quasinormal modes (QNMs) \cite{VishveshwaraStability1970,Vishveshwara1970,Press1971}. These oscillations describe part of the relaxation of a perturbed black hole toward equilibrium  \cite{Price1972}.
%
An important development in the study of black hole QNMs was the identification of a correspondence between their oscillation spectrum and the properties of an unstable circular orbit of photons (UCOP). 
Early investigations by Ferrari and Mashhoon established analytical approximations to black hole quasinormal frequencies in the eikonal regime \cite{FerrariMashhoon1984}.
This geometric connection was subsequently formulated explicitly by Cardoso et al.~\cite{Cardoso2009},
who related the eikonal quasinormal frequencies to the angular frequency and instability timescale of unstable circular null geodesics in static, spherically symmetric, asymptotically flat spacetimes. They also investigated the stability of equatorial circular geodesics in rotating Myers--Perry black holes, which reduce to Kerr in four dimensions.
%
The eikonal or geometric optics limit refers to the limit where the large angular harmonic number of the mode becomes very large ($\ell\gg 1$). This gives solutions that oscillate rapidly in comparison to the background curvature scale.
In this correspondence, the orbital angular frequency determines the leading oscillation frequency, while the Lyapunov exponent governing radial perturbations of the UCOP determines the damping rate. The correspondence was further generalised to Kerr black holes by Yang et al.~\cite{YangEtAl2012} who expressed the real part of the eikonal QNM frequency as a linear combination of the orbital and precessional frequencies of the UCOP, while the imaginary part remains controlled by the radial instability.

%
One important property of the Kerr spacetime is the separability of the Hamilton-Jacobi equation for geodesic motion, which leads to the Carter constant and complete integrability of the geodesic equations~\cite{Carter1968,FrolovEtAl2017}.
In addition, the relevant field equations admit separation of variables in Kerr; in particular, scalar-field propagation and the Teukolsky equations for electromagnetic and gravitational perturbations can be reduced to separate radial and angular equations~\cite{Teukolsky1972,Teukolsky1973}.
These simplifications do not necessarily hold in a generic stationary axisymmetric geometry. In particular, Hamilton-Jacobi separability of the null-geodesic equations and separability of the field equation are logically distinct assumptions, and neither is guaranteed away from the Kerr geometry. This motivates a formulation of the eikonal QNM-photon-orbit correspondence that depends only on the local geometry near the relevant null geodesic.

A natural framework for describing the geometry near a null geodesic is provided by the Penrose limit, which associates a plane-wave spacetime with a neighbourhood of the reference null trajectory. The geometric foundations of this construction are reviewed in detail by Blau \cite{BlauLectureNotes}. In particular, Blau et al. \cite{BlauEtAl2004} established a covariant characterisation of the plane-wave profile in terms of the curvature tensor evaluated along the null geodesic in a parallel-transported frame. Their work provides a general geometric construction of the Penrose limit. 

The connection between Penrose limits and black-hole quasinormal modes was subsequently developed by Fransen \cite{Fransen2023}, who showed how the plane-wave geometry near trapped null geodesics can reproduce the expected eikonal QNM behaviour, including the characteristic frequency associated with the polar motion. Further developments by Giataganas, Kehagias, and Riotto \cite{GiataganasEtAl2024} investigated photon rings and their Penrose limits in a broad class of axisymmetric black-hole geometries.
These studies demonstrate the usefulness of the Penrose-limit framework while providing different approaches to obtaining the transverse geometry and its associated frequencies. However, unlike the present construction, the explicit Kerr construction of Ref.~\cite{Fransen2023} makes use of Hamilton--Jacobi separability and the hidden symmetries of the Kerr geometry. Similarly, Giataganas et al.~\cite{GiataganasEtAl2024} consider a class of spacetimes admitting separable Hamilton--Jacobi equations.
%
Related progress has also been made using the light-ring correspondence without explicitly constructing a Penrose limit. In particular, Glampedakis et al.~\cite{GlampedakisEtAl2017} developed a post-Kerr spectroscopy formalism
that exploits the established eikonal correspondence between the UCOP and the fundamental QNM frequencies.
Their analysis includes the original Johannsen-Psaltis geometry \cite{JohannsenPsaltis2011}, which generally lacks Kerr's Hamilton-Jacobi separability. 

Motivated by these developments, in this work we formulate a local construction around an equatorial UCOP in stationary, axisymmetric, and equatorially reflection-symmetric spacetimes. Our approach provides a simple and direct construction of the local transverse geometry using only the metric and its derivatives evaluated at the reference photon orbit.
In particular, it retains both the radial instability scale $\lambda$ and the stable polar oscillation frequency $\nu_p$, allowing the unstable and stable transverse dynamics to be treated within a unified framework.
%
The distinction between these two transverse scales is particularly relevant away from vacuum Kerr, where they need not coincide. We examine their relation to the local plane-wave description and the resulting near-equatorial scalar eikonal spectrum. We also discuss the curvature relation that connects the difference of their squared values to the null projection of the effective stress-energy tensor along the reference orbit.
We first recover the Kerr behaviour and compare the corresponding predictions with available numerical QNM results.
We then examine
the original Johannsen--Psaltis metric as an example outside the separable Kerr-like mass-function family. This application illustrates that the local orbit and transverse stability calculations can be carried out without introducing a Carter-like constant. Additional applications to the rotating Bardeen, Hayward, and Kiselev geometries are presented in Appendix~\ref{app:examp}.

Our objective is therefore not to replace the general covariant Penrose-limit construction or the established light-ring correspondence, but to derive the transverse matrix directly from the metric derivatives evaluated on the reference circular null orbit and
examine its applicability across different rotating geometries.
%
The subsequent Penrose limit isolates the transverse plane-wave geometry, whose characteristic scales determine the local eikonal QNM frequencies.
The interpretation of the resulting frequencies as global QNMs remains subject to the assumptions of the eikonal and near-equatorial approximations.
The construction therefore does not assume global Hamilton-Jacobi separability, global separability of the original field equation, or complete integrability of the background null-geodesic dynamics. We restrict our attention to the near-equatorial eikonal sector. The reference null geodesic is therefore an equatorial UCOP.
In the strict equatorial branch, characterised by
$|m|\simeq \ell$, with the co-rotating (prograde) and counter-rotating (retrograde) families corresponding to the two orientations of the equatorial photon orbit. 

The paper is organised as follows. In Sec.~\ref{sec:geometry}, we introduce the local geometry around a reference null geodesic and construct the Penrose-limit metric using null Fermi coordinates. In Sec.~\ref{sec:null-orbit}, we establish the conditions for equatorial circular null orbits in stationary, axisymmetric spacetimes. In Sec.~\ref{sec:transverse-matrix}, we derive the transverse matrix directly from the local Hessian of the null function. In Sec.~\ref{sec:transverse-dynamics}, we examine the radial instability and stable polar oscillations. In Sec.~\ref{sec:eikonal-qnm}, we derive the corresponding near-equatorial eikonal QNM frequency prescription from the scalar wave equation in the Penrose-limit geometry. In Sec.~\ref{sec:curvature-matter}, we establish the relation between the transverse scales
and the null projection of the effective stress-energy tensor.
We also introduce the rotating mass-function family.
In Sec.~\ref{sec:applications}, we apply the construction to Kerr
and Johannsen--Psaltis metrics. Finally, Sec.~\ref{sec:conclusion} summarises our main findings, discusses the limitations of the local correspondence, and outlines possible extensions.
The appendices provide the equivalence between the local circular-orbit and effective-potential conditions, the curvature derivation of the Penrose-limit matrix, and the construction of the parallel-transported transverse frame.
Throughout this work, we use geometrised units ($G=c=1$) and adopt the metric signature $(-,+,+,+)$.

\section{Local geometry and the Penrose limit}
\label{sec:geometry}

\subsection{Coordinates adapted to the reference orbit}

Let
\begin{equation}
    \gamma:\; U \mapsto x^\mu_\gamma(U)
\end{equation}
denote the reference null geodesic $\gamma$, parametrised by an affine parameter $U$.
Throughout this work, $\left.\cdot\right|_\gamma$ denotes evaluation along this geodesic. Its tangent vector is
\begin{equation}
 k^\mu=\frac{dx^\mu_\gamma}{dU}.
 \label{eq:tagent}
\end{equation}
%
Following the null Fermi-coordinate construction of Blau, Frank, and Weiss~\cite{BlauFrankWeiss2006}, we introduce a parallel-transported null frame
\begin{equation}
 \{k^\mu,n^\mu,e^\mu_1,e^\mu_2\},
\end{equation}
satisfying
\begin{equation}
 k^2=n^2=0,
 \qquad
 k\cdot n=1,
 \qquad
 e_i\cdot e_j=\delta_{ij},
 \qquad
 k\cdot e_i=n\cdot e_i=0.
\label{eq:null-frame-normalization}
\end{equation}
The frame vectors satisfy
\begin{equation}
\nabla_k k^\mu=0,
\qquad
\nabla_k n^\mu=0,
\qquad
\nabla_k e_i^\mu=0.
\label{eq:fermi-frame-transport}
\end{equation}

Using this frame, we construct null Fermi coordinates
\begin{equation}
y^\mu=(U,V,X^1,X^2),
\end{equation}
where $U$ labels points on the reference geodesic and $(V,X^1,X^2)$ parametrise nearby points through geodesics emanating from $\gamma$ in the corresponding frame directions.
Since the reference geodesic is located at
$V=X^1=X^2=0$,
%
%
the metric components in null Fermi coordinates satisfy
\begin{equation}
G_{AB}\big|_\gamma=\eta_{AB},
\qquad
\eta_{AB}=
\begin{pmatrix}
0&1&0&0\\
1&0&0&0\\
0&0&1&0\\
0&0&0&1
\end{pmatrix},
\label{eq:adapted-normalization}
\end{equation}
and $\partial_CG_{AB}\big|_\gamma=0$.
%
Such coordinates exist locally along an affinely parametrised null geodesic. This is a standard geometric result and does not impose any additional restriction on the spacetime curvature.
%
The coordinate $U$ labels position along the reference orbit, while
$V$ parametrises displacement in the auxiliary null direction $n^\mu$ and
$X^1$, $X^2$ describe the two spacelike transverse directions. For an equatorial circular orbit these may be chosen locally to coincide with the radial and polar directions.
A nearby point to the reference orbit can be written schematically as
\begin{equation}
 x^\mu(U,V,X^i)
 =
 x^\mu_\gamma(U)
 +
 V n^\mu(U)
 +
 X^i e^\mu_i(U)
 +\cdots \,.
\label{eq:local-coordinate-expansion}
\end{equation}


\subsection{Local metric expansion}

We now express our spacetime metric 
$g_{\mu\nu}$
in the coordinates $y^\mu$
adapted to the reference null geodesic $\gamma$
%
%
The spacetime geometry is unchanged by this coordinate transformation. Denoting the metric components in the adapted coordinates by $G_{\alpha \beta}$, we have
\begin{equation}
ds^2
=
G_{\alpha \beta}(U,V,X^i)\,dy^\alpha dy^\beta,
\end{equation}
where
\begin{equation}
G_{\alpha\beta}
=
g_{\mu\nu}
\frac{\partial x^\mu}{\partial y^\alpha}
\frac{\partial x^\nu}{\partial y^\beta}.
\label{eq:adapted-metric-transformation}
\end{equation}

We now expand the metric in the transverse directions around the
reference orbit. Schematically,
\begin{equation}
\begin{aligned}
G_{\mu\nu}(U,V,X^i)
={}&
G_{\mu\nu}\big|_\gamma
+
G_{\mu\nu,V}\big|_\gamma V
+
G_{\mu\nu,i}\big|_\gamma X^i
\\
&+
\frac12\Big(
G_{\mu\nu,VV}\big|_\gamma V^2
+
2G_{\mu\nu,Vi}\big|_\gamma VX^i
+
G_{\mu\nu,ij}\big|_\gamma X^iX^j
\Big)
\\
&+
\mathcal{O}\big((|V|+|X|)^3\big).
\end{aligned}
\label{eq:local-metric-expansion}
\end{equation}
In null Fermi coordinates, the first derivatives of the metric vanish along the reference geodesic. The transverse expansion at fixed $V=0$ therefore begins at quadratic order,
\begin{equation}
G_{AB}(U,0,X^i)
=
\eta_{AB}
+
\frac12 G_{AB,ij}\big|_\gamma X^iX^j
+
\mathcal{O}(X^3).
\end{equation}
%
%
The quadratic coefficients encode the leading transverse corrections to the locally inertial metric.
%
The metric therefore contains, among other terms,
\begin{equation}
ds^2 =
2\,dU\,dV
+
\delta_{ij}dX^i dX^j +
\frac12 G_{UU,ij}\big|_\gamma X^iX^j\,dU^2
+\cdots 
\label{eq:metric-quadratic}
\end{equation}
This motivates the definition
\begin{equation}
 A_{ij}
 :=
 \frac12
 G_{UU,ij}\big|_\gamma .
 \label{eq:A-local-definition}
\end{equation}
At this stage, $A_{ij}$ is simply the coefficient of the quadratic
transverse correction to the metric component along the reference
null direction.

\subsection{Penrose scaling}

To isolate the leading geometry close to the null orbit, let us introduce the
Penrose scaling
\begin{equation}
 X^i=\epsilon\,\mathcal{X}^i,
 \qquad
 V=\epsilon^2\mathcal{V},
 \qquad
 \epsilon\rightarrow0.
 \label{eq:penrose-scaling}
\end{equation}
Following Ref.~\cite{Yoo}, we note that the Penrose scaling admits a subleading longitudinal coordinate freedom. In particular, we may introduce
\begin{equation}
    U=\mathcal{U}
    + \epsilon^2 \sigma(\mathcal{U})\mathcal{V},
    \label{eq:penrose-longitudinal-freedom}
\end{equation}
where $\sigma$ is an arbitrary real function~\cite{BlauLectureNotes,Yoo}.
On the reference geodesic, $\mathcal{V}=0$, so that $U=\mathcal{U}$ and the affine parametrisation of the reference orbit remains unchanged.
This transformation introduces only subleading terms in the rescaled metric and therefore does not modify the resulting Penrose-limit geometry. The freedom associated with $\sigma$ is fixed in Appendix~\ref{app:null-momentum}.

The leading terms in the local metric all scale as $\epsilon^2$:
\begin{equation}
 2\,dU\,dV\sim\epsilon^2,
 \qquad
 \delta_{ij}dX^i dX^j\sim\epsilon^2,
 \qquad
 A_{ij}X^iX^j \,dU^2\sim\epsilon^2.
\end{equation}
Other quadratic terms are subleading under the same scaling.
After removing the common factor $\epsilon^2$ and taking the limit, we relabel $(\mathcal{U},\mathcal{V},\mathcal{X}^i)$ as $(U,V,X^i)$. The local geometry becomes the Brinkmann plane wave
\begin{equation}
 ds^2_{\rm PL}
 =
 2\,dU\,dV
 +
 \delta_{ij}dX^i dX^j
 +
 A_{ij}X^iX^j\,dU^2 .
 \label{eq:penrose}
\end{equation}
For a stationary circular orbit, the matrix $A_{ij}$ is constant along the reference geodesic. It contains the quadratic transverse geometry that will determine both the local null-ray dynamics and the eikonal QNM spectrum.

\section{Reference circular null orbit}
\label{sec:null-orbit}

We consider a four-dimensional stationary, axisymmetric spacetime with coordinates $x^\mu=(t,r,\theta,\phi)$ and line element
\begin{equation}
ds^2=
g_{tt}\,dt^2
+2g_{t\phi}\,dt\,d\phi
+g_{\phi\phi}\,d\phi^2
+g_{rr}\,dr^2
+g_{\theta\theta}\,d\theta^2,
 \label{eq:metric-general}
\end{equation}
where all metric coefficients depend only on $r$ and $\theta$.
We assume that the spacetime admits a circular null geodesic at constant $r=r_o$ and $\theta=\theta_o$, where the subscript $o$ denotes quantities evaluated on the reference circular orbit.
We choose $\theta_o=\frac{\pi}{2}$.
Let $U$ be an affine parameter along the reference curve
$\gamma:U\mapsto x^\mu_\gamma(U)$, with the tangent vector $k^\mu$ given in Eq.~\eqref{eq:tagent}.

Because the orbit has constant $r$ and $\theta$, its tangent has only
$t$ and $\phi$ components,
\begin{equation}
 k^\mu
 =
 \left(
 \frac{dt}{dU},
 0,
 0,
 \frac{d\phi}{dU}
 \right).
\end{equation}
Introducing the coordinate angular velocity
\begin{equation}
 \Omega_o
 =
 \left.\frac{d\phi}{dt}\right|_\gamma
 =
\left. \frac{d\phi/dU}{dt/dU}\right|_\gamma,
 \label{eq:Omegae}
\end{equation}
we may write
\begin{equation}
 k^\mu
 =
 \frac{dt}{dU}
 \left(
 1,0,0,\Omega_o
 \right).
\end{equation}
%
We define the Killing vector field
\begin{equation}
 K
 =
 \partial_t+\Omega_o\,\partial_\phi ,
 \label{eq:K-def}
\end{equation}
where $\Omega_o$ is kept constant throughout the neighbourhood of the reference orbit. 
The prograde and retrograde circular null orbits generally have different values of $\Omega_o$. Throughout the derivation we consider a single reference orbit and suppress the orbital branch index for simplicity. The construction is applied separately to each branch.
Along $\gamma$, we have
\begin{equation}
 k^\mu
 =
 \alpha K^\mu \big|_{\gamma},
 \qquad
 \alpha
 :=
 \frac{dt}{dU}.
 \label{eq:k-alpha}
\end{equation}
On the reference orbit we denote the corresponding angular velocity by
$\Omega_o$.
Along the reference circular null geodesic, stationarity and axisymmetry imply that $dt/dU$ and $d\phi/dU$ are constant (see Appendix~\ref{app:V-F-equivalence}). Consequently, integrating Eq.~\eqref{eq:k-alpha} and Eq.~\eqref{eq:Omegae} gives
\begin{equation}
    t-t_0=\alpha U,
    \qquad
    \phi-\phi_0=\alpha\Omega_o U,
    \label{eq:orbit-coordinate-relation}
\end{equation}
where the origin of the affine parameter is chosen such that $U=0$ at $(t_0,\phi_0)$.

The squared norm of the Killing vector field $K$ is
\begin{equation}
 F(r,\theta)
 :=
 g(K,K)
 =
 g_{tt}
 +2\Omega_o g_{t\phi}
 +\Omega_o^2 g_{\phi\phi}.
 \label{eq:F}
\end{equation}
The vector field $K$ is null on the reference geodesic $\gamma$, but is not necessarily null away from it.
Since
\begin{equation}
 g_{\mu\nu}k^\mu k^\nu
 =
 \alpha^2 F \big|_\gamma,
\end{equation}
the null condition for the reference curve is
\begin{equation}
 F|_\gamma=0.
 \label{eq:null}
\end{equation}
The condition $F=0$ ensures that $K$ is null at the corresponding point, but does not by itself guarantee that the constant-$r$, constant-$\theta$ curve is geodesic. 
As is shown in  Appendix~\ref{app:V-F-equivalence}, the transverse geodesic equations additionally require
\begin{equation}
 \partial_rF|_\gamma=0,
 \qquad
 \partial_\theta F|_\gamma=0,
 \label{eq:geodesic-conditions}
\end{equation}
where all the derivatives are taken at a fixed $\Omega_o$. Thus the reference orbit is a stationary point of the null function in the transverse directions.
For an equatorially reflection-symmetric spacetime, since $F(r,\theta)=F(r,\pi-\theta)$, the condition $F_{,\theta}=0$ is automatically satisfied on the
equatorial plane. The nontrivial orbit equations reduce to
\begin{equation}
 F(r_o,\pi/2)=0,
 \qquad
 F_{,r}(r_o,\pi/2)=0.
 \label{eq:orbit-system}
\end{equation}
These equations determine the reference circular null orbit locally. No global solution of the null-geodesic system is required.

\section{The transverse matrix}
\label{sec:transverse-matrix}

As derived in Appendix~\ref{app:curvature-profile}, the transverse matrix is related to a particular component of the Riemann curvature tensor and the Hessian of $F$, evaluated along the reference null geodesic by
\begin{equation}
 A_{ij}
 =
 -R_{UiUj}\big|_\gamma 
 \,
 =
 \frac{\alpha^2}{2}
 \frac{\partial^2F}{\partial X^i\partial X^j}\bigg|_\gamma
 \, .
 \label{eq:A-curvature}
\end{equation}
%
%
%
%
%
The scalar $F$ was previously defined in Eq.~\eqref{eq:F} using the original stationary, axisymmetric coordinates $(t,r,\theta,\phi)$. Since $F$ depends only on $r$ and $\theta$, with $\Omega_o$ held fixed, its second derivatives with respect to the adapted transverse coordinates $X^i$ can be expressed using the chain rule.
\begin{align}
    \frac{\partial ^2 F}{\partial X^i \partial X^j}
    &= \left(
    \frac{\partial r }{\partial X^i}
    \frac{\partial^2 F}{\partial r^2}
    +
    \frac{\partial \theta}{\partial X^i}
    \frac{\partial^2 F}{\partial \theta \partial r }
    \right)\frac{\partial r}{\partial X^j}
    +
    \frac{\partial F}{\partial r}
    \frac{\partial^2 r}{\partial X^i \partial X^j}
    \\
    &\quad+
    \left(
    \frac{\partial \theta }{\partial X^i}
    \frac{\partial^2 F}{\partial \theta^2}
    +
    \frac{\partial r}{\partial X^i}
    \frac{\partial^2 F}{\partial r \partial \theta }
    \right)\frac{\partial \theta}{\partial X^j}
    +
    \frac{\partial F}{\partial \theta}
    \frac{\partial^2 \theta}{\partial X^i \partial X^j}.
\end{align}
At the reference circular null orbit, the conditions~\eqref{eq:geodesic-conditions} hold. Therefore, the terms proportional to the first derivatives of $F$ vanish when evaluated on the UCOP.
Those two terms can be calculated by evaluating the transverse components of the parallel-transported frame\footnote{One need not stick to the parallel-transported frame because the two-dimensional spatial section of a null ray bundle is observer independent, namely the final result is frame independent as long as the frame is normal to the null ray. But we take the consistency of using the frame associated with the null Fermi coordinate (see Appendix~\ref{app:parallel-transport}). } . 

To evaluate the parallel-transported frame, we choose the transverse frame to be initially aligned with the normalised radial and polar directions in the $(t,r,\theta,\phi)$ coordinate system.
As shown in Appendix~\ref{app:parallel-transport}, the parallel-transported transverse vectors can be written along the reference null geodesic as
\begin{equation}
\begin{aligned}
e_1^\mu(U)
&=
\hat e_r^\mu(U)
-\beta_r(U-U_0)k^\mu(U),\\
e_2^\mu(U)
&=
\hat e_\theta^\mu(U),
\end{aligned}
\label{eq:transverse-frame-original}
\end{equation}
where
\begin{equation}
\hat e_r^\mu=
\left(0,\frac{1}{\sqrt{g_{rr}}},0,0\right)_\gamma,
\qquad
\hat e_\theta^\mu=
\left(0,0,\frac{1}{\sqrt{g_{\theta\theta}}},0\right)_\gamma,
\end{equation}
and
\begin{equation}
\beta_r=
\left.
\frac{\partial_r K_\phi}
{2\sqrt{g_{rr}}K_\phi}
\right|_\gamma.
\end{equation}
Here $U_0$ denotes the point at which the transported frame is initialised. 
%
The correction to the radial vector is proportional to the null tangent $k^\mu$. 
%
%
Therefore, the radial and polar projections of the transported frame are
\begin{equation}
\begin{aligned}
e_1^r &= \frac{1}{\sqrt{g_{rr}}},
& e_1^\theta &= 0,\\
e_2^r &= 0,
& e_2^\theta &= \frac{1}{\sqrt{g_{\theta\theta}}}.
\end{aligned}
\label{eq:transverse-frame-projections}
\end{equation}
Identifying the adapted transverse coordinate basis with the parallel-transported vectors along the reference orbit,
\begin{equation}
e_i^\mu
=
\left.
\frac{\partial x^\mu}{\partial X^i}
\right|_\gamma,
\end{equation}
we obtain the Jacobian components
\begin{equation}
\frac{\partial r}{\partial X^1} \bigg|_\gamma
= \frac{1}{\sqrt{g_{rr}}} \, ,\qquad
\frac{\partial \theta}{\partial X^2} \bigg|_\gamma
= \frac{1}{\sqrt{g_{\theta \theta}}} \, ,
\qquad
\frac{\partial r}{\partial X^2} \bigg|_\gamma
= \frac{\partial \theta}{\partial X^1} \bigg|_\gamma
= 0 \,.
\end{equation}
The metric components appearing on the right-hand side are evaluated at the reference orbit.
Substituting these relations into the second-order chain rule and using Eq.~\eqref{eq:A-curvature}, we obtain, for a diagonal $(r,\theta)$ transverse metric,
the components of the transverse matrix in the locally orthonormal radial--polar basis
\begin{equation}
 \frac{A_{ij}}{\alpha^2}
 =
 \frac12
 \begin{pmatrix}
 F_{,rr}/g_{rr} &
 F_{,r\theta}/\sqrt{g_{rr}g_{\theta\theta}}
 \\[2mm]
 F_{,r\theta}/\sqrt{g_{rr}g_{\theta\theta}} &
 F_{,\theta\theta}/g_{\theta\theta}
 \end{pmatrix}\bigg|_\gamma .
 \label{eq:A-coordinate}
\end{equation}
Therefore, the transverse plane-wave matrix is obtained
directly from the local Hessian of $F=K^\mu K_\mu$,
evaluated on the reference orbit.
%
Due to the equatorial reflection symmetry,
for a reference orbit at the equator $\theta=\pi/2$,
\begin{equation}
F_{,r\theta}\big|_\gamma=0,
\end{equation}
so the radial and polar directions are already principal directions of the transverse matrix.
%

\section{Local transverse dynamics}
\label{sec:transverse-dynamics}
For an equatorially reflection-symmetric geometry, the mixed transverse component $A_{12}$ vanishes on an equatorial circular null orbit.
Therefore, the normalised radial and polar directions are already principal directions of the transverse matrix.
The diagonal components are precisely the eigenvalues
\begin{equation}
A_{11}=\Lambda_+=\kappa^2,
\qquad
A_{22}=\Lambda_-=-\nu^2.
\label{eq:eigenvaluees}
\end{equation}
%
Identifying the transverse coordinates as $X\equiv X^1$ and $Y\equiv X^2$,  corresponding to the radial and polar directions, respectively, the Penrose-limit metric takes the diagonal form
\begin{equation}
 ds^2_{\rm PL}
 =
 2\,dU\,dV
 +
 dX^2+dY^2
 +
 \left(\kappa^2X^2-\nu^2Y^2\right)dU^2.
 \label{eq:penrose-diagonal}
\end{equation}
The transverse geodesic equation in the Penrose geometry is
\begin{equation}
 \frac{d^2X^i}{dU^2}
 =
 A^i{}_j X^j.
\end{equation}
In the principal basis,
\begin{equation}
 \frac{d^2X}{dU^2}
 =
 \kappa^2X,
 \qquad
 \frac{d^2Y}{dU^2}
 =
 -\nu^2Y.
 \label{eq:transverse-geodesics}
\end{equation}
The first equation gives
\begin{equation}
 X(U)\sim e^{\kappa U},
\end{equation}
so $\kappa$ is the instability rate measured with respect to the affine coordinate $U$.
Using the relation between the affine parameter and the original time coordinate established in Eq.~\eqref{eq:orbit-coordinate-relation}, the growing transverse perturbation can be expressed as
\begin{equation}
 X(t)\sim e^{(\kappa/\alpha)t}.
\end{equation}
This motivates the coordinate-time Lyapunov exponent identification as
\begin{equation}
 \lambda=\frac{\kappa}{\alpha}.
 \label{eq:lambda}
\end{equation}
The second equation in Eq.~\eqref{eq:transverse-geodesics} gives
oscillatory motion,
\begin{equation}
 Y(U)\sim e^{\pm i\nu U}.
\end{equation}
The corresponding coordinate-time stable transverse polar frequency is
\begin{equation}
 \nu_p=\frac{\nu}{\alpha}.
 \label{eq:nu-perp}
\end{equation}
Hence the two eigenvalues of the same local matrix $A_{ij}$ encode the unstable and stable transverse scales $\lambda$,\ $\nu_p$.

\section{Eikonal quasinormal modes in the local geometry}
\label{sec:eikonal-qnm}
%
Having identified the unstable radial and stable polar directions, we now investigate the scalar wave dynamics in the corresponding plane-wave geometry.
We use the diagonal metric obtained in Eq.~\eqref{eq:penrose-diagonal}, with $\kappa$ and $\nu$ denoting the radial instability rate and polar oscillation frequency measured with respect to the affine parameter $U$.
The two transverse directions will lead to an inverted harmonic oscillator and an ordinary harmonic oscillator, respectively.

\subsection{Scalar wave equation and transverse oscillator problems}

To investigate how waves propagate in the vicinity of an unstable circular photon orbit, we examine the behaviour of a massless scalar field in the Penrose-limit geometry constructed around the reference null geodesic.
The scalar field $\Psi$ satisfies the massless Klein-Gordon equation,
\begin{equation}
\Box\Psi= \nabla_\mu \nabla^\mu \Psi = 0.
\end{equation}
Solving this in our Penrose-limit, the equation becomes
\begin{equation}
    [2\partial_U \partial_V - (\kappa^2 X^2 - \nu^2 Y^2)\partial^2_V + \partial^2_X + \partial^2_Y] \Psi = 0\,.
    \label{eq:KG-1}
\end{equation}
Following a procedure similar to that in Ref.~\cite{Yoo},
and using the fact that the metric is independent of $U$ and $V$, we propose the following form for the massless scalar field
\begin{equation}
\Psi
=
e^{-i\widetilde{\omega}U}
e^{ipV}
\mathcal{X}(X)\mathcal{Y}(Y),
\label{eq:wave-ansatz}
\end{equation}
where $\widetilde{\omega}$ is the frequency conjugate to $U$, while
$p$ is the momentum conjugate to the null coordinate $V$. The derivatives with respect to $V$ and $U$
are
\begin{equation}
\partial_V\Psi = i p\Psi\,,\quad \partial_U\Psi = -i \widetilde{\omega} \Psi \, .
\end{equation}
Substituting Eq.~\eqref{eq:wave-ansatz} into Eq.~\eqref{eq:KG-1} and dividing by $\Psi$, we obtain
\begin{equation}
    2p\widetilde{\omega}
    +p^2(\kappa^2X^2-\nu^2Y^2)
    +\frac{1}{\mathcal{X}}
    \frac{d^2\mathcal{X}}{dX^2}
    +\frac{1}{\mathcal{Y}}
    \frac{d^2\mathcal{Y}}{dY^2}
    =0.
    \label{eq:KG-2}
\end{equation}
As the $X$ and $Y$-dependent terms are independent, we can split~\eqref{eq:KG-2} in two equations by introducing the constants $\mu_X$ and $\mu_Y$ as
\begin{equation}
\left[
-\frac{d^2}{dX^2}
-
p^2\kappa^2X^2
\right]
\mathcal{X}
=
\mu_X\mathcal{X},
\label{eq:unstable-oscillator}
\end{equation}
and
\begin{equation}
\left[
-\frac{d^2}{dY^2}
+
p^2\nu^2Y^2
\right]
\mathcal{Y}
=
\mu_Y\mathcal{Y}\,,
\label{eq:stable-oscillator}
\end{equation}
%
%
where
\begin{equation}
2p\widetilde{\omega}
=
\mu_X+\mu_Y\,.
\label{eq:separation-condition}
\end{equation}
For the moment, we consider $p$ to be real and positive. As shown in Appendix~\ref{app:null-momentum}, this choice is consistent with both the prograde and retrograde branches.

The stable $Y$ direction corresponds to an ordinary harmonic oscillator with effective potential
\begin{equation}
    V_Y(Y)=p^2\nu^2Y^2.
\end{equation}
For $p>0$ and $\nu>0$, imposing normalisability of the transverse wavefunction gives the discrete spectrum
\begin{equation}
    \mu_Y
    =
    2p\nu
    \left(
        n_Y+\frac12
    \right),
    \qquad
    n_Y=0,1,2,\ldots .
    \label{eq:muY}
\end{equation}
The integer $n_Y$ counts stable transverse excitations away from the reference equatorial orbit.
In contrast, the unstable $X$ direction corresponds to an inverted harmonic oscillator with effective potential
\begin{equation}
    V_X(X)=-p^2\kappa^2X^2.
\end{equation}
To obtain the resonant spectrum of the inverted harmonic oscillator, we introduce the analytic continuation
\begin{equation}
    p \rightarrow iq,\qquad q>0,
\end{equation}
where $q$ is an auxiliary real parameter. Equation~\eqref{eq:unstable-oscillator} then becomes
\begin{equation}
    \left[
        -\frac{d^2}{dX^2}
        +q^2\kappa^2X^2
    \right]
    \mathcal{X}
    =
    \mu_X\mathcal{X}.
\end{equation}
This is the equation of an ordinary harmonic oscillator, whose discrete eigenvalues are
\begin{equation}
    \mu_X
    =
    2q\kappa
    \left(n_X+\frac12\right),
    \qquad n_X=0,1,2,\ldots .
\end{equation}
Performing the inverse analytic continuation $q\rightarrow-ip$, we recover the inverted harmonic oscillator and obtain its resonant eigenvalues
\begin{equation}
    \mu_X
    =
    -2ip\kappa
    \left(n_X+\frac12\right).
    \label{eq:muX}
\end{equation}
This choice of analytic continuation corresponds to the outgoing resonant solutions of the inverted harmonic oscillator. With the time dependence $e^{-i\widetilde{\omega}U}$, it gives a negative imaginary part of the local frequency, describing decay towards the future.
The integer $n_X$ labels the radial resonances and is identified with the QNM overtone number. In what follows, we write $n_X\equiv n$.

Substituting Eqs.~\eqref{eq:muY} and \eqref{eq:muX} into Eq.~\eqref{eq:separation-condition}, the factor $p$ cancels and the local Penrose-limit frequency becomes
\begin{equation}
\widetilde{\omega}
=
\nu
\left(
n_Y+\frac12
\right)
-
i\kappa
\left(
n+\frac12
\right).
\label{eq:local-frequency}
\end{equation}
This expression already separates the two transverse contributions
\begin{equation}
\operatorname{Re}\widetilde{\omega}
=
\nu
\left(
n_Y+\frac12
\right),
\end{equation}
which comes from the stable transverse oscillator, and
\begin{equation}
\operatorname{Im}\widetilde{\omega}
=
-\kappa
\left(
n+\frac12
\right),
\end{equation}
which comes from the unstable transverse direction.

\subsection{Matching to the stationary frequency}

The asymptotic mode dependence in the original stationary coordinates is
\begin{equation}
\Psi
\propto
e^{-i\omega t+im\phi}.
\end{equation}
Without loss of generality, we choose the orientation of the azimuthal coordinate such that the black hole rotates in the positive $\phi$ direction. 
We take $m>0$ for prograde modes and $m<0$ for retrograde modes, as explained in Appendix~\ref{app:azimuthal-orientation}.
It should be noted that the values of $\Omega_o$ and $\nu_p$ depend on the sign of $m$, and $m\Omega_o>0$. 
%
%
Using the coordinate relations along the reference circular null orbit obtained in Eq.~\eqref{eq:orbit-coordinate-relation}, the stationary phase can be written as
\begin{align}
-i\omega t+im\phi
={}&
-i\omega t_0+im\phi_0 -i\alpha(\omega-m\Omega_o)U.
\end{align}
Neglecting the constant phase and comparing the $U$-dependent contribution with the factor $e^{-i\widetilde{\omega}U}$, we obtain
\begin{equation}
\widetilde{\omega}
=
\alpha(\omega-m\Omega_o).
\label{eq:phase-match}
\end{equation}
%
%
%
Using \eqref{eq:lambda} and \eqref{eq:nu-perp}, we obtain
\begin{equation}
\omega
=
m\Omega_o
+
\left(
n_Y+\frac12
\right)\nu_p
-
i
\left(
n+\frac12
\right)\lambda.
\label{eq:qnm-local}
\end{equation}
The three terms have a direct local interpretation:
\begin{align}
m\Omega_o
&\qquad \text{orbital phase accumulation},
\\
\left(
n_Y+\frac12
\right)\nu_p
&\qquad \text{stable polar oscillations},
\\
-i
\left(
n+\frac12
\right)\lambda
&\qquad \text{decay generated by the unstable direction}.
\end{align}

It is useful to clarify the relation between the stable polar frequency introduced here and the precession frequencies commonly used
in the Kerr literature. Our $\nu_p$ is the frequency of small stable polar oscillations about the equatorial reference orbit. In the notation of Fransen~\cite{Fransen2023}, this quantity corresponds to $\omega_{\rm prec}$. It should not be identified with the precession frequency $\Omega_{\rm prec}$ used by Yang et al.~\cite{YangEtAl2012}. In the equatorial limit, the latter measures the mismatch between the azimuthal and polar motions, and the two conventions are related by
\begin{equation}
    \Omega_\theta = \nu_p,
    \qquad
    \Omega_{\rm prec}
    =
    \Omega_o- ( \mathrm{sgn}(m)) \, \nu_p ,
\end{equation}
where $\mathrm{sgn}(m)$ is sign of $m$.
Thus, despite the similar terminology, $\nu_p$ is a polar oscillation frequency rather than the azimuthal precession frequency.

\subsection{Near-equatorial mode identification}

The Penrose-limit calculation is local. To connect the stable polar excitation number $n_Y$ to the usual global angular QNM numbers, motivated by the identification in the Kerr metric as in Ref.~\cite{Fransen2023}, we use
\begin{equation}
n_Y
=
\ell-|m|.
\label{eq:ny-identification}
\end{equation}
Substituting Eq.~\eqref{eq:ny-identification} into Eq.~\eqref{eq:qnm-local} gives
\begin{equation}
\omega_{\ell mn}
=
m\Omega_o
+
\left(
\ell-|m|+\frac12
\right)\nu_p
-
i
\left(
n+\frac12
\right)\lambda.
\label{eq:qnm-main}
\end{equation}
We emphasise that the separation used in this section is a separation of the \emph{local Penrose-limit wave equation}. It does not require global separability of either the scalar wave equation or the Hamilton-Jacobi equation in the original spacetime.

\section{Curvature and matter}
\label{sec:curvature-matter}

As derived in Appendix~\ref{app:curvature-profile}, the transverse matrix is related to the Riemann curvature tensor along the reference null geodesic by Eq.~\eqref{eq:A-curvature}.
%
%
Contracting over the two transverse directions, the corresponding Ricci tensor component is
\begin{equation}
R_{UU}
=
\delta^{ij}R_{UiUj}
=
-\delta^{ij}A_{ij}
= -{\rm Tr}\,A\,.
\label{eq:Ruu-trace}
\end{equation}
%
Contracting Einstein's equation with the null tangent $k^\mu$ gives
\begin{equation}
 R_{UU}
 =
 8\pi T_{UU},
\end{equation}
because the terms proportional to
$g_{\mu\nu}k^\mu k^\nu$ vanish.
Hence
\begin{equation}
 {\rm Tr}\,A
 =
 -8\pi T_{UU}.
 \label{eq:trace-A}
\end{equation}
Using
\begin{equation}
 {\rm Tr}\,A
 =
 \kappa^2-\nu^2,
\end{equation}
together with
\begin{equation}
 k^\mu=\alpha K^\mu,
 \qquad
 T_{UU}
 =
 \alpha^2 T_{\mu\nu}K^\mu K^\nu,
\end{equation}
and dividing by $\alpha^2$, we obtain
\begin{equation}
\lambda^2-\nu_p^2 = -8\pi T_{\mu\nu}K^\mu K^\nu.
\label{eq:matter-splitting}
\end{equation}
Thus the unstable and stable polar scales are not independent.
Their squared difference is fixed by the null projection of the
effective stress-energy tensor evaluated on the reference orbit.
%
%
It follows that whenever the particular null projection $T_{\mu\nu}K^\mu K^\nu$ vanishes on the orbit, we have $\lambda=\nu_p$. 
%
We also note that, in principle, the values of $\lambda$ and $\nu_p$ can be extracted by combining two mode frequencies associated with the same reference photon orbit.
Consider two modes $(\ell_1,m_1,n)$ and $(\ell_2,m_2,n)$ with $m_1m_2>0$, $m_1\neq m_2$, and the same polar excitation number,
\begin{equation}
    n_Y=\ell_1-|m_1|=\ell_2-|m_2|.
\end{equation}
Then, we obtain
\begin{equation}
    \frac{
        m_2\omega_{\ell_1,m_1,n}
        -m_1\omega_{\ell_2,m_2,n}
    }{
        m_2-m_1
    }
 =
    \left(n_Y+\frac12\right)\nu_p
    -i\left(n+\frac12\right)\lambda.
    \label{eq:qnm-frequency-combination-general}
\end{equation}
This combination eliminates the orbital frequency $\Omega_o$.
In particular, for the fundamental transverse excitations, $n_Y=n=0$, we obtain
\begin{equation}
    \frac{
        m_2\omega_{|m_1|,m_1,0}
        -m_1\omega_{|m_2|,m_2,0}
    }{
        m_2-m_1
    }
    =
    \frac12(\nu_p-i\lambda).
    \label{eq:qnm-frequency-combination-fundamental}
\end{equation}
Combining this expression with the relation between the transverse frequencies and the effective stress-energy tensor \eqref{eq:matter-splitting}, we obtain
\begin{equation}
    T_{\mu\nu}K^\mu K^\nu
    =
    \frac{1}{2\pi}
    \mathrm{Re}
    \left[
        \left(
            \frac{
                m_2\,\omega_{|m_1|,m_1,0}
                -m_1\,\omega_{|m_2|,m_2,0}
            }{
                m_2-m_1
            }
        \right)^2
    \right].
    \label{eq:emt-qnm-combination}
\end{equation}
Hence, the null projection of the effective stress-energy tensor at the reference photon orbit can be inferred from two quasinormal mode frequencies.
%
%
%

To be specific, let us consider the following form of the metric:
\begin{align}
 ds^2={}&-
 \left(1-\frac{2\mathcal M(r)r}{\Sigma}\right)dt^2
 -\frac{4a\,\mathcal M(r)r\sin^2\theta}{\Sigma}dt\,d\phi
 +\frac{\Sigma}{\Delta}dr^2
 +\Sigma d\theta^2
 \nonumber\\
 &+\sin^2\theta
 \left[
 r^2+a^2+
 \frac{2a^2\mathcal M(r)r\sin^2\theta}{\Sigma}
 \right]d\phi^2,
 \label{eq:mass-function-metric}
\end{align}
where $\mathcal M (r)$ is a mass function and
\begin{equation}
 \Sigma=r^2+a^2\cos^2\theta,
 \qquad
 \Delta=r^2+a^2-2\mathcal M (r)r.
\end{equation}
This family of metrics encompasses the Kerr geometry and the rotating Bardeen, Hayward, and Kiselev geometries for appropriate choices of the mass function $\mathcal M (r)$.
On the equatorial circular null orbit, the null projection of the
effective stress-energy tensor reduces to
\begin{equation}
 T_{\mu\nu}K^\mu K^\nu
 =
 \frac{\Delta_o(1-a\Omega_o)^2}{8\pi r_o^4}
 \left(2\mathcal M'_o-r_o\mathcal M''_o\right).
 \label{eq:mass-function-projection}
\end{equation}
Consequently,
\begin{equation}
\lambda^2-\nu_p^2
=
- \frac{\Delta_o(1-a\Omega_o)^2}{r_o^4} \left(2\mathcal M'_o-r_o\mathcal M''_o\right).
\label{eq:mass-function}
\end{equation}
Equivalently, using the effective matter variables,
\begin{equation}
 \lambda^2-\nu_p^2
 =
 -8\pi
 \frac{\Delta_o}{r_o^2}
 (1-a\Omega_o)^2
 (\rho+P_\theta)_o.
 \label{eq:matter-fluid}
\end{equation}
These expressions provide a direct local relation between the transverse QNM scales and the effective matter content of the rotating geometry.

\section{Applications}
\label{sec:applications}

We apply our local construction to the Kerr and Johannsen-Psaltis geometries, comparing our results with available numerical data and the post-Kerr approximation, respectively. Additional applications to the rotating Bardeen, Hayward, and Kiselev geometries are presented in Appendix~\ref{app:examp}.
The mode numbers considered in the following applications are summarised in Table~\ref{tab:mode-selection}. Representative numerical values of the orbital and transverse stability quantities for the geometries beyond Kerr are presented in Table~\ref{tab:numerical-orbits} for both orbital branches at $a/M=0.5$. 
%
\begin{table}[h!]
    \centering
    \begin{tabular}{clccc}
        \hline\hline
        Figures & Geometry & $\ell$ & $m$ & $n_Y$ \\
        \hline
        \ref{fig:kerr_real}--\ref{fig:kerr_damping} & Kerr 
        & $4$ & $\pm4,\pm3$ & $0,1$ \\

        \ref{fig:kerr_convergence_real}--\ref{fig:kerr_convergence_damping} & Kerr
        & $4,5,6,7$ & $\pm\ell,\pm(\ell-1)$ & $0,1$ \\
        
        \ref{fig:jp_qnm} & Johannsen-Psaltis
        & $4$ & $\pm4,\pm3$ & $0,1$ \\

        \ref{fig:jp_postkerr} & Johannsen-Psaltis (comparison)
        & $4$ & $\pm4$ & $0$\\

        \ref{fig:bardeen_qnm} & Bardeen
        & $4$ & $\pm4,\pm3$ & $0,1$ \\

        \ref{fig:hayward_qnm} & Hayward
        & $4$ & $\pm4,\pm3$ & $0,1$ \\

        \ref{fig:kiselev_qnm} & Kiselev
        & $4$ & $\pm4,\pm3$ & $0,1$ \\
        \hline\hline
    \end{tabular}
    \caption{
        Mode numbers considered in the numerical applications.
        All frequencies correspond to massless scalar perturbations with radial overtone number $n=0$.
    }
    \label{tab:mode-selection}
\end{table}
%
\begin{table}[h!]
    \centering
    \small
    \setlength{\tabcolsep}{4pt}
    \begin{tabular}{lcccccc}
        \hline\hline
        Spacetime & Deformation parameters
        & Branch & $r_o/M$ & $M\Omega_o$
        & $M\lambda$ & $M\nu_p$ \\
        \hline
        Kerr & None
        & Prograde
        & 2.347296 & 0.244125 & 0.185918 & 0.185918 \\
        &
        & Retrograde
        & 3.532089 & -0.162915 & 0.190089 & 0.190089 \\
        \hline
        Bardeen & $q/M=0.2$
        & Prograde
        & 2.29487 & 0.247742 & 0.182835 & 0.186381 \\
        & 
        & Retrograde
        & 3.50590 & -0.163593 & 0.189702 & 0.191259 \\
        \hline
        Hayward & $q/M=0.2$
        & Prograde
        & 2.343913 & 0.244322 & 0.185563 & 0.185910 \\
        & 
        & Retrograde
        & 3.530895 & -0.162941 & 0.190033 & 0.190137 \\
        \hline
        Kiselev & $k=0.02,\ w_q=-2/3$
        & Prograde
        & 2.43839 & 0.22593 & 0.16619 & 0.169517 \\
        & 
        & Retrograde
        & 3.62097 & -0.145098 & 0.16556 & 0.172961 \\
        \hline
        Johannsen--Psaltis & $\epsilon_3=0.5$
        & Prograde
        & 2.287929 & 0.250559 & 0.182133 & 0.184438 \\
        & 
        & Retrograde
        & 3.515127 & -0.163707 & 0.190550 & 0.191558 \\
        \hline\hline
    \end{tabular}
    \caption{
        Numerical values of the equatorial circular null orbit radius $r_o$, orbital frequency $\Omega_o$, radial Lyapunov exponent $\lambda$, and polar oscillation frequency $\nu_p$ for the rotating geometries considered in this work.
        Both prograde and retrograde orbital branches are shown for a fixed spin parameter $a/M=0.5$.
    }
    \label{tab:numerical-orbits}
\end{table}

\subsection{Kerr metric example}
For the Kerr case, the mass function $\mathcal M (r)$ in Eq.~\eqref{eq:mass-function-metric} is a constant,
\begin{equation}
 \mathcal M (r)=M,
\end{equation}
so the effective stress-energy tensor vanishes and the vacuum result is recovered
\begin{equation}
 \lambda_{\rm Kerr}
 =
 \nu_{p,{\rm Kerr}}.
\end{equation}
After matching the normalisation of the null tangent, the transverse matrix agrees with the Kerr Penrose-limit result of Ref.~\cite{Fransen2023}. This provides an analytic benchmark for the local construction.

Before considering the general Kerr metric, let us check the Schwarzschild case as a reference.
In the Schwarzschild limit, we obtain
\begin{equation}
 r_o=3M,
 \qquad M|\Omega_o|=M\lambda=M\nu_p
 =
 \frac{1}{3\sqrt{3}}.
\end{equation}
For $\ell=4$ and $n=0$, the local Penrose-limit prediction is
\begin{equation}
\begin{aligned}
M {\rm Im}(\omega_{\rm PL})= {\color{purple}-} \frac{1}{9}M{\rm Re}(\omega_{\rm PL})
&=
-\frac{1}{6\sqrt{3}}
\simeq
-0.096225.
\end{aligned}
\end{equation}
\begin{equation}
 M\omega_{\rm PL}
 \simeq
 0.866025-0.096225\,i\,.
\end{equation}
The corresponding numerical scalar Schwarzschild QNM frequency is
$M\omega_{\rm num} \simeq 0.867416-0.096392\,i$ as reported in Table~I of Ref.~\cite{MamaniEtAl2022}.
We quantify the accuracy of the local approximation by defining the absolute relative errors
\begin{equation}
    \mathcal{E}_{\mathrm{R}}
    =
    100
    \left|
    \frac{
        \operatorname{Re}(\omega_{\mathrm{PL}})
        -
        \operatorname{Re}(\omega_{\mathrm{num}})
    }{
        \operatorname{Re}(\omega_{\mathrm{num}})
    }
    \right|,
    \qquad
    \mathcal{E}_{\mathrm{I}}
    =
    100
    \left|
    \frac{
        \operatorname{Im}(\omega_{\mathrm{PL}})
        -
        \operatorname{Im}(\omega_{\mathrm{num}})
    }{
        \operatorname{Im}(\omega_{\mathrm{num}})
    }
    \right|,
    \label{eq:relError}
\end{equation}
where $\omega_{\mathrm{PL}}$ and $\omega_{\mathrm{num}}$ denote the local approximation and the numerical QNM frequency, respectively. Both errors are expressed as percentages.
The relative differences between the local Penrose-limit prediction and the numerical Schwarzschild QNM frequency for $\ell=4$ and $n=0$ are approximately $\mathcal{E}_{\mathrm{R}}\simeq 0.16\%$ for the real part and $\mathcal{E}_{\mathrm{I}}\simeq 0.17\%$ for the imaginary part.

\begin{figure}[h!]
    \centering
    \includegraphics[width=\textwidth]
    {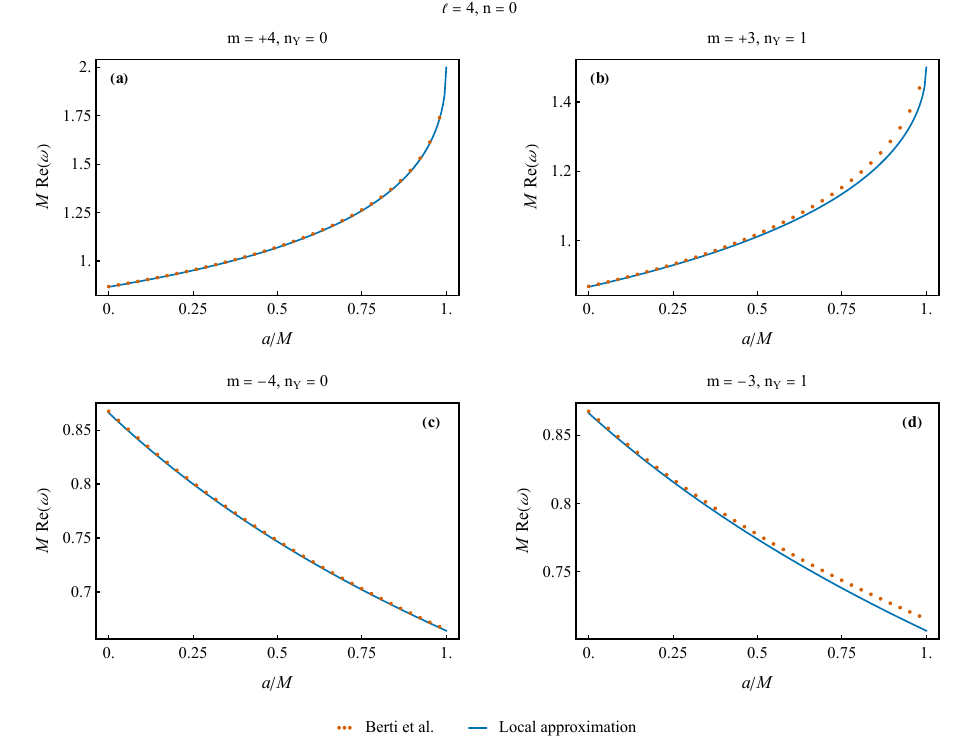}
    \caption{
        Real part of the scalar quasinormal mode frequencies
        of the Kerr black hole as a function of the
        dimensionless spin parameter $a/M$, for
        $\ell=4$ and $n=0$.
        The numerical results of Berti et al.~\cite{BertiRingdownData} (points)
        are compared with the local approximation developed
        in this work (solid lines).
        The upper and lower panels correspond to prograde
        and retrograde modes, respectively, with
        $n_Y=\ell-|m|$.
    }
    \label{fig:kerr_real}
\end{figure}

\begin{figure}[h!]
    \centering
    \includegraphics[width=\textwidth]
    {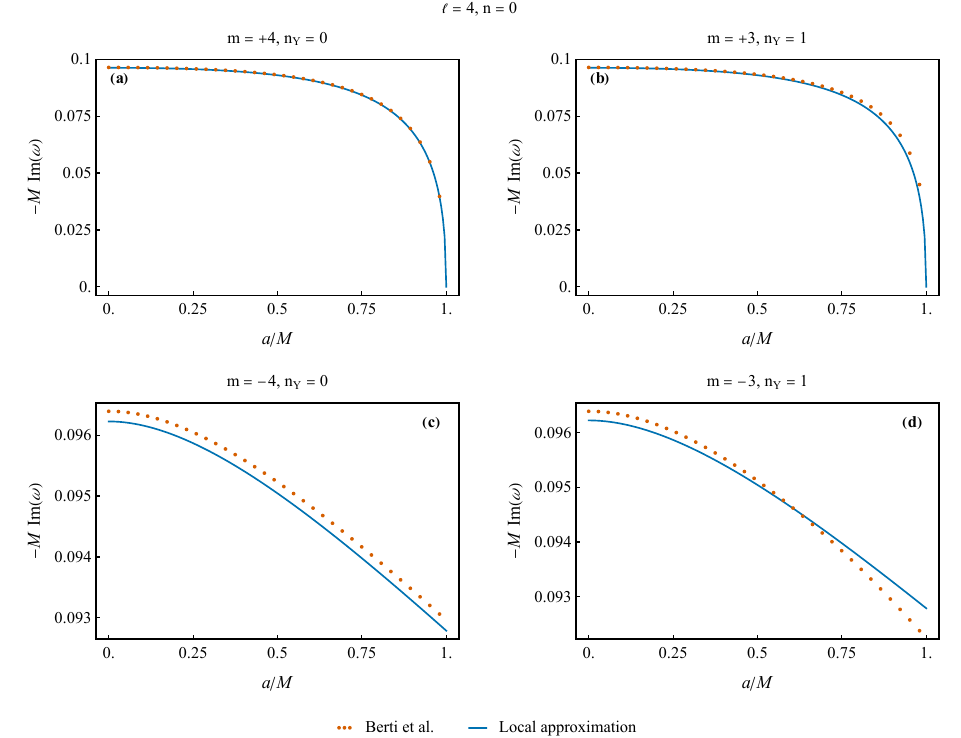}
    \caption{
        Damping rates of the scalar quasinormal modes of the Kerr black hole as a function of $a/M$, for $\ell=4$ and $n=0$.
        The numerical results of Berti et al.~\cite{BertiRingdownData} (points) are compared with the local approximation developed in this work (solid lines). The upper and lower panels correspond to prograde and retrograde modes, respectively, with
        $n_Y=\ell-|m|$.
    }
    \label{fig:kerr_damping}
\end{figure}

\begin{figure}[h!]
    \centering
    \includegraphics[width=\textwidth]
    {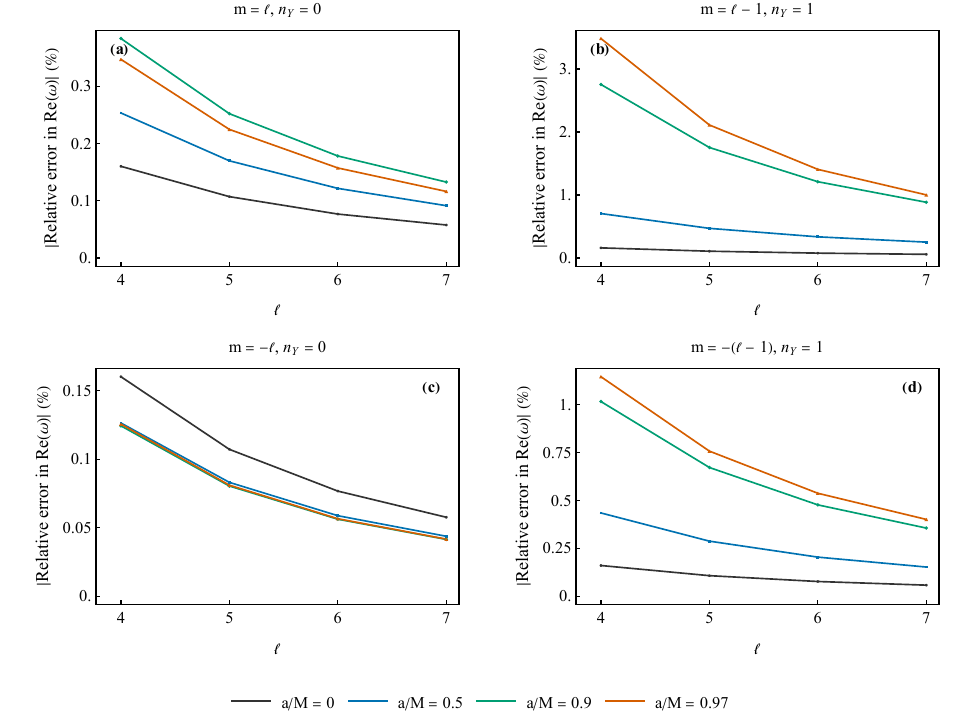}
    \caption{
        Absolute relative errors~\eqref{eq:relError} in the real part of the scalar QNM frequencies of the Kerr black hole, comparing the local approximation with the numerical results of Berti et al.~\cite{BertiRingdownData}.
        The errors are expressed as percentages and shown as functions of the angular mode number $\ell$, for $n=0$ and four values of the dimensionless spin parameter, $a/M=0$, $0.5$, $0.9$ and $0.97$. Both prograde and retrograde modes with
        $n_Y=0$ and $n_Y=1$ are considered.
    }
    \label{fig:kerr_convergence_real}
\end{figure}

\begin{figure}[h!]
    \centering
    \includegraphics[width=\textwidth]
    {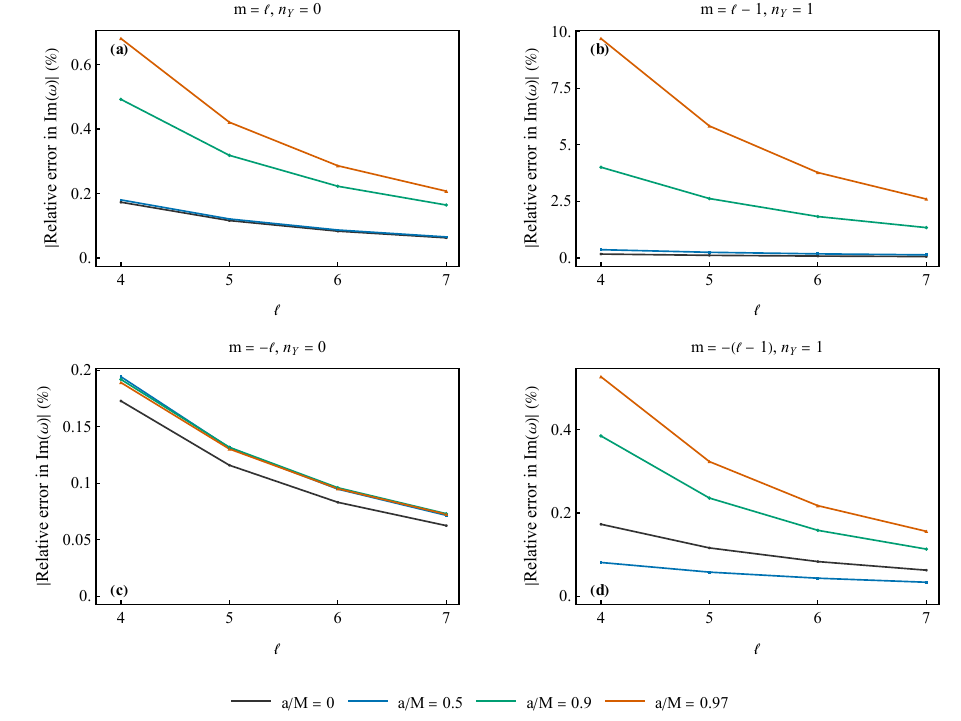}
    \caption{
        Absolute relative errors~\eqref{eq:relError} in the imaginary part of the scalar QNM frequencies of the Kerr black hole, comparing the local approximation with the numerical results of Berti et al.~\cite{BertiRingdownData}. The mode selection and spin parameters are the same as in Fig.~\ref{fig:kerr_convergence_real}.
    }
    \label{fig:kerr_convergence_damping}
\end{figure}

Figures~\ref{fig:kerr_real} and \ref{fig:kerr_damping} compare the local QNM approximation with the numerical scalar Kerr QNM frequencies of Berti et al.~\cite{BertiRingdownData} for $\ell=4$ and $n=0$. Both prograde and retrograde modes are considered, with transverse excitation numbers $n_Y=0$ and $n_Y=1$.
To examine the accuracy of the local approximation as $\ell$ increases, Figs.~\ref{fig:kerr_convergence_real} and \ref{fig:kerr_convergence_damping} show the absolute relative errors in the real part of the QNM frequency and the damping rate, respectively, while keeping $n_Y=\ell-|m|$ fixed. The errors generally decrease with increasing $\ell$, consistent with the expected behaviour of the approximation in the eikonal regime.
%
%

\subsection{Johannsen--Psaltis example}
\label{subsec:jp-example}

As an example beyond the rotating mass-function family, we consider the original Johannsen--Psaltis (JP) geometry~\cite{JohannsenPsaltis2011}. This stationary, axisymmetric spacetime introduces a dimensionless deformation parameter $\epsilon_3$ and reduces to the Kerr metric when $\epsilon_3=0$. 
Unlike the family of metrics defined in Eq.~\eqref{eq:mass-function-metric}, the original JP metric does not generally admit Hamilton--Jacobi separability, making it a particularly relevant example for testing our local construction.
The line element is given by
\begin{align}
ds^2={}&
-(1+h)\left(1-\frac{2Mr}{\Sigma}\right)dt^2
-\frac{4aMr\sin^2\theta}{\Sigma}
(1+h)\,dt\,d\phi
+\frac{\Sigma(1+h)}
{\Delta+a^2h\sin^2\theta}\,dr^2
\nonumber\\
&+\Sigma\,d\theta^2
+\left[
\sin^2\theta
\left(
r^2+a^2+
\frac{2a^2Mr\sin^2\theta}{\Sigma}
\right)
+\frac{ha^2(\Sigma+2Mr)\sin^4\theta}{\Sigma}
\right]d\phi^2,
\label{eq:jp-metric}
\end{align}
where
\begin{equation}
\Sigma=r^2+a^2\cos^2\theta,
\qquad
\Delta=r^2-2Mr+a^2,
\end{equation}
and the deformation function is
\begin{equation}
h(r,\theta)
=
\frac{\epsilon_3 M^3r}{\Sigma^2}.
\label{eq:jp-deformation}
\end{equation}
%
%
%
%
\begin{figure}[htbp]
    \centering
    \includegraphics[width=\textwidth]
    {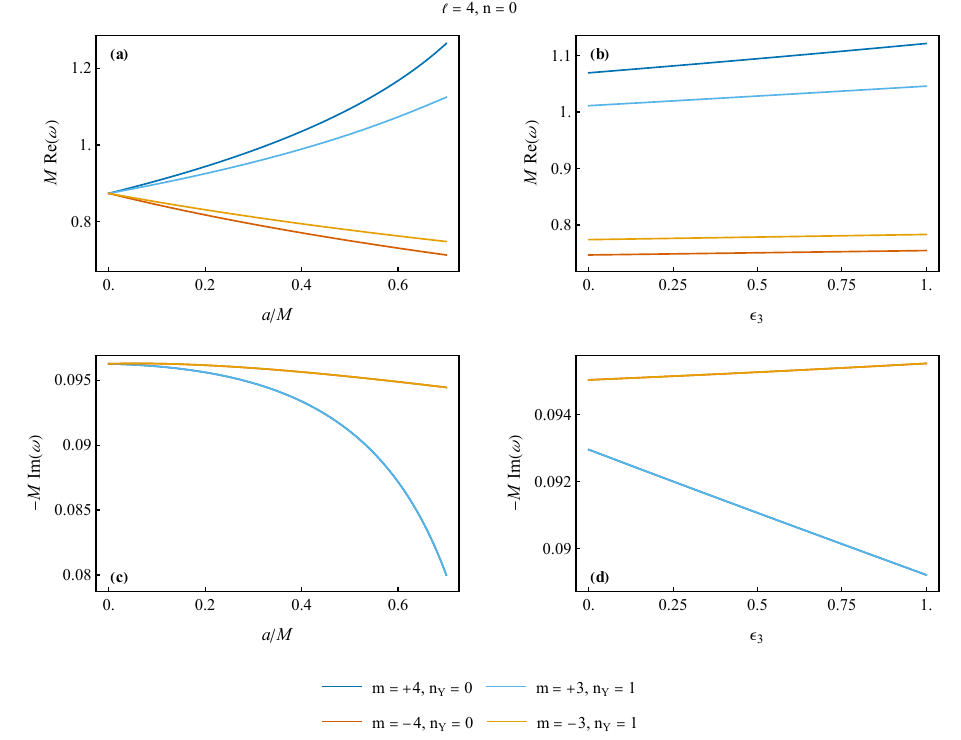}
    \caption{
        Quasinormal mode frequencies of the Johannsen-Psaltis geometry for $\ell=4$ and $n=0$.
        The upper and lower panels show the real part of the frequency and the damping rate, respectively.
        The left column shows the dependence on $a/M$ at fixed $\epsilon_3=0.5$, while the right column shows the dependence on $\epsilon_3$ at fixed $a/M=0.5$.
        Blue and orange curves correspond to prograde and retrograde modes, respectively, with stable transverse excitation numbers $n_Y=0$ and $n_Y=1$.
        The damping rates are independent of $n_Y$ within the local approximation.
    }
    \label{fig:jp_qnm}
\end{figure}
Figure~\ref{fig:jp_qnm} shows the dependence of the QNM frequencies on the spin and deformation parameters. As in the additional examples presented in Appendix~\ref{app:examp}, increasing the spin leads to an increase in the real frequencies of prograde modes and a decrease in those of retrograde modes. The damping rates decrease for both branches, with a more pronounced reduction for prograde modes.
At fixed spin, increasing $\epsilon_3$ leads to an increase in the real frequencies of both orbital branches, with a stronger dependence for prograde modes. In contrast, the damping rates exhibit opposite trends: the prograde damping rate decreases, whereas the retrograde damping rate increases.

To compare our results with an existing approach applicable to the JP geometry, we evaluate the first-order post-Kerr approximation of Glampedakis et al.~\cite{GlampedakisEtAl2017}.
In this approach, the orbital frequency $\Omega_o^{\mathrm{PK}}$ and the radial Lyapunov exponent $\gamma_o^{\mathrm{PK}}$ are expanded around their Kerr values to first order in the metric deformation, where "PK" denotes Post-Kerr.
Evaluating these first-order expressions at $a/M=0.5$ and $\epsilon_3=0.5$, we obtain
\begin{equation}
M\Omega_o^{\mathrm{PK}}=0.250275,
\qquad
M\gamma_o^{\mathrm{PK}}=0.182084,
\end{equation}
for the prograde orbit, and
\begin{equation}
M\Omega_o^{\mathrm{PK}}=-0.163705,
\qquad
M\gamma_o^{\mathrm{PK}}=0.190520,
\end{equation}
for the retrograde orbit.
The orbital frequencies and radial Lyapunov exponents obtained from the two approaches show close agreement at these parameter values, with a maximum relative difference of approximately $0.11\%$, occurring in the prograde orbital frequency.

\begin{figure}[htbp]
    \centering
    \includegraphics[width=\textwidth]
    {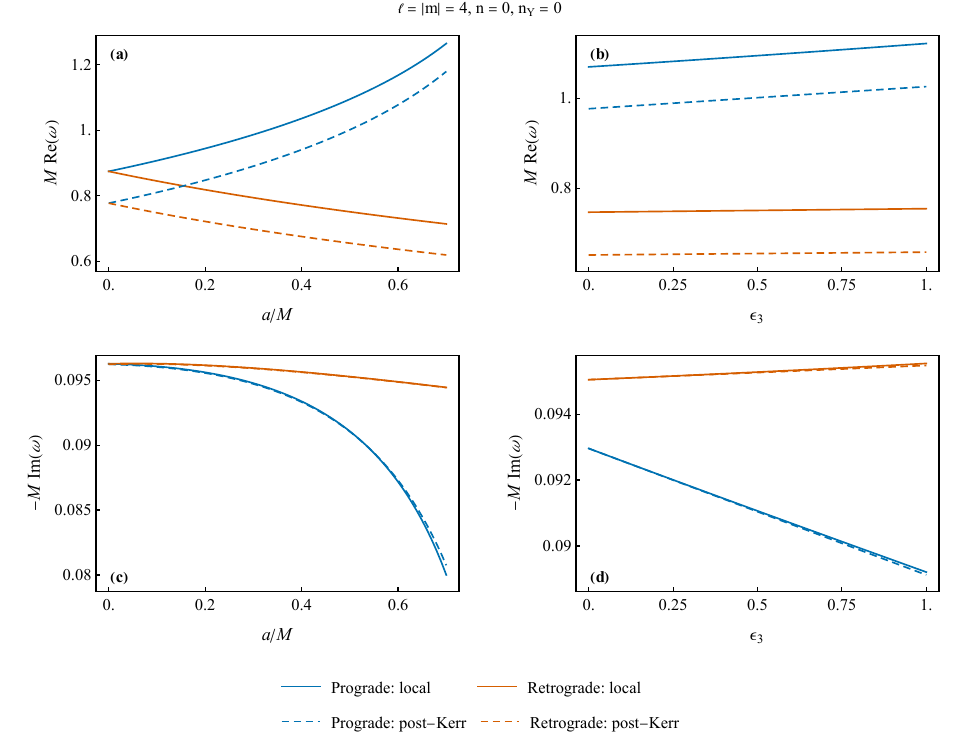}
    \caption{
        Comparison between the local QNM approximation developed in this work (solid lines) and the first-order post-Kerr approximation of Glampedakis et al. without Kerr correction (dashed lines) for the Johannsen-Psaltis geometry. The modes considered satisfy $\ell=|m|=4$, $n=0$, and $n_Y=0$. The upper and lower panels show the real part of the frequency and the damping rate,
        respectively.
        The left column shows the dependence on $a/M$ at fixed $\epsilon_3=0.5$, while the right column shows the dependence on $\epsilon_3$ at fixed $a/M=0.5$.
        Blue and orange curves correspond to prograde and retrograde modes, respectively.
    }
    \label{fig:jp_postkerr}
\end{figure}

Figure~\ref{fig:jp_postkerr} 
shows the comparison in terms of the QNM frequencies over a range of spin and deformation parameters. Both approaches exhibit similar qualitative behaviour, with particularly close agreement in the damping rates.
A more pronounced difference is observed in the real part of the QNM frequencies. This is partly associated with the stable polar contribution retained in our frequency prescription, Eq.~\eqref{eq:qnm-local}, which introduces an additional term. Even for the lowest polar excitation, $n_Y=0$, this contribution remains nonzero and is given by $\nu_p/2$.
The JP example therefore illustrates how the local Penrose-limit construction can recover the orbital and radial instability properties of equatorial photon orbits while also determining their stable polar dynamics, without requiring global Hamilton-Jacobi separability.

%
\section{Conclusion and discussion}
\label{sec:conclusion}

In this work, we developed a local method to approximate the near-equatorial eikonal QNM frequencies of a massless scalar field in stationary, axisymmetric, and equatorially reflection-symmetric black-hole spacetimes. The method uses the local geometry of an equatorial unstable circular null orbit and does not require global separability of the scalar wave equation or the Hamilton--Jacobi equation for null geodesics, or complete integrability of null-geodesic motion.
For this purpose, we introduced local coordinates adapted to the reference circular null orbit and applied the Penrose limit to obtain a plane-wave spacetime. By analysing the transverse geodesic and wave equations, we showed that radial instability and stable polar oscillations correspond to an inverted harmonic oscillator and an ordinary harmonic oscillator, respectively. We then related the local resonant frequencies to the original stationary frequencies by matching the phases along the reference orbit.

Our main results are as follows. First, the local eikonal QNM frequencies are given by Eq.~(\ref{eq:qnm-main}). The three terms describe orbital phase accumulation, stable polar oscillations, and decay due to radial instability, respectively. In the spherically symmetric limit, the dependence on $m$ cancels between the first and second terms, recovering the known result of Cardoso et al.~\cite{Cardoso2009}.

Second, we showed that the difference $\lambda^2-\nu_p^2$ is related to the local Ricci curvature and, through Einstein's equation, to the null projection of the effective stress-energy tensor. This relation connects the two transverse scales to the local curvature and effective matter content. In vacuum Kerr spacetime, we recover $\lambda=\nu_p$. However, this equality is not unique to Kerr and also holds whenever the corresponding null projection vanishes.

The method requires the metric form in Eq.~(\ref{eq:metric-general}), equatorial reflection symmetry, and an equatorial circular null orbit with radial instability and stable polar motion. To demonstrate its applicability, we evaluated the circular orbits and transverse stability scales in the rotating Bardeen, Hayward, and Kiselev geometries and the Johannsen--Psaltis metric, which is generally nonseparable. In Kerr, we reproduced the known Penrose-limit result and compared our predictions with numerical scalar QNM frequencies. As shown in Figs.~\ref{fig:kerr_convergence_real} and
\ref{fig:kerr_convergence_damping}, the agreement improves as $\ell$ increases for fixed $n_Y$. Even at $\ell=4$, the relative errors in the real part and damping rate are below 1 \% for the cases with $m=\pm\ell$. However, the accuracy depends on the mode and spin. For example, the damping-rate error reaches approximately 10 \% at high spin for $m=\ell-1$.

Our analysis is limited to the eikonal and near-equatorial regimes, requiring $\ell\gg1$ and $n_Y=\ell-|m|\ll\ell$. Thus, the method does not describe all QNM modes. Furthermore, the local resonance condition alone does not guarantee global QNMs satisfying the ingoing boundary condition at the horizon and the outgoing boundary condition at infinity. The correspondence with global QNMs, including the identification of angular mode numbers in nonseparable spacetimes, therefore requires further study.

A possible extension is to consider non-equatorial trapped photon orbits. In general, the radial and polar coordinates vary along these orbits, making the transverse matrix $A_{ij}=A_{ij}(U)$ dependent on the affine parameter. The description using independent oscillators with constant coefficients is then no longer valid. This requires analysing transverse geodesic and wave equations with varying coefficients.

Finally, our method may be useful for black-hole spectroscopy beyond Kerr. However, the present analysis is restricted to a massless scalar field. Applications to gravitational-wave observations require studying gravitational perturbations and possible couplings to additional fields in non-vacuum or modified-gravity backgrounds. Further work is also needed to test the accuracy at finite angular mode numbers, establish the correspondence with global QNMs, and compare the predictions with observable modes. Within these approximations, our results may provide a useful benchmark for global numerical calculations.

\section*{Acknowledgments}

This work was supported in part by JSPS KAKENHI Grant No.~JP24K07027 (C.Y.), JP25K07281 (C.Y.), JP25K07306 (A.I.), and 26K25627(A.I.).

\appendix

\section{Equivalence between the effective-potential and local circular-orbit conditions}
\label{app:V-F-equivalence}

In this appendix, we show explicitly that the local circular-orbit conditions given in Eqs.~\eqref{eq:null} and \eqref{eq:geodesic-conditions} are equivalent to the usual effective-potential conditions
\begin{equation}
    V=0,
    \qquad
    \partial_i V=0.
\end{equation}
Here $i\in\{r,\theta\}$ denotes a radial or polar coordinate direction.
For the stationary axisymmetric metric given in Eq.~\eqref{eq:metric-general}, the corresponding momenta associated with the Killing directions $\partial_t$ and $\partial_\phi$ are conserved
\begin{equation}
    p_t=-E,
    \qquad
    p_\phi=L,
\end{equation}
where $p_\mu=g_{\mu\nu}\dot x^\nu$.
Here a dot denotes differentiation with respect to the affine parameter $U$. Using the definition of the conserved momenta, we obtain
\begin{align}
    -E &= g_{tt}\dot t+g_{t\phi}\dot\phi,\\
    L &= g_{t\phi}\dot t+g_{\phi\phi}\dot\phi.
\end{align}
Solving this system for $\dot t$ and $\dot\phi$ gives
\begin{align}
    \dot t
    &=
    \frac{Eg_{\phi\phi}+Lg_{t\phi}}{g_{t\phi}^2-g_{tt}g_{\phi\phi}},
    \\
    \dot\phi
    &=
    -\frac{Eg_{t\phi}+Lg_{tt}}{g_{t\phi}^2-g_{tt}g_{\phi\phi}}.
\end{align}

On the reference circular null geodesic, $r$ and $\theta$ are constant. Therefore, the metric components appearing in these expressions are constant along the orbit. Since $E$ and $L$ are conserved, it follows that
\begin{equation}
    \dot t=\alpha=\mathrm{constant},
    \qquad
    \dot\phi=\alpha\Omega_o=\mathrm{constant}.
\end{equation}
This establishes the coordinate relations given in Eq.~\eqref{eq:orbit-coordinate-relation}.
The null geodesic Hamiltonian can therefore be written as
\begin{equation}
H=\frac12
\left(
g^{rr}p_r^2
+
g^{\theta\theta}p_\theta^2
+
V
\right)=0,
\end{equation}
where the effective potential is
\begin{equation}
V:=g^{tt}E^2-2g^{t\phi}EL+g^{\phi\phi}L^2.
\end{equation}

For fixed conserved momenta $E,L$ , we define
\begin{equation}
    \Omega(r,\theta;E,L)
    :=
    \frac{\dot\phi}{\dot t},
\end{equation}
where $\dot t\neq0$. Unlike $\Omega_o$, this quantity generally depends on $r$ and $\theta$. On the reference circular null orbit, we have
\begin{equation}
    \Omega\big|_\gamma=\Omega_o,
    \qquad
    \dot r=\dot\theta=0.
\end{equation}
%
%
Using $p_\mu=g_{\mu\nu}\dot x^\nu$, the effective potential can also be expressed in terms of the velocities
\begin{align}
V
&=
g_{tt}\dot t^{\,2}
+
2g_{t\phi}\dot t\,\dot\phi
+
g_{\phi\phi}\dot\phi^{\,2}
\\
&=
\dot t^{\,2}
\left(
g_{tt}
+
2\Omega g_{t\phi}
+
\Omega^2 g_{\phi\phi}
\right).
\end{align}
Since $\Omega\big|_\gamma=\Omega_o$, the definition of $F$ in Eq.~\eqref{eq:F} gives, on the reference orbit
\begin{equation}
    V\big|_\gamma
    =
    \dot t_o^{\,2}F\big|_\gamma.
\end{equation}
The present construction assumes $\dot t_o\neq0$ along the reference orbit, as required for the definition of $\Omega_o$.
The null condition gives, at the reference orbit,
\begin{equation}
    V\big|_\gamma = 0
    \quad\Longleftrightarrow\quad
    F\big|_\gamma = 0 .
\end{equation}

We now compare the derivatives of $V$ and $F$ in a transverse direction $x^i$.
An important distinction in the following calculations is that $V$ is differentiated at fixed conserved momenta $E,L$, whereas $F$ is differentiated at fixed angular velocity $\Omega_o$. 
%
Starting from
\begin{equation}
    V=g^{AB}p_Ap_B,
\end{equation}
where $A,B\in\{t,\phi\}$, we obtain
\begin{equation}
    \partial_iV
    =
    (\partial_i g^{AB})p_Ap_B,
\end{equation}
because $p_t=-E$ and $p_\phi=L$ are constant.
Using the inverse-metric identity
\begin{equation}
    \partial_i g^{AB}
    =
    -g^{AC}g^{BD}\partial_i g_{CD},
\end{equation}
we find
\begin{align}
    \partial_i V
    &=
    -(\partial_i g_{CD})
    (g^{CA}p_A)(g^{DB}p_B)
    \\
    &=
    -(\partial_i g_{CD})\dot x^C\dot x^D.
\end{align}
Evaluating this expression at the circular orbit, where $\dot\phi=\Omega_o\dot t$, gives
\begin{equation}
    \left.\partial_i V\right|_{E,L;o}
    =
    -\dot t_o^{\,2}
    \left(
    \partial_i g_{tt}
    +
    2\Omega_o\partial_i g_{t\phi}
    +
    \Omega_o^2\partial_i g_{\phi\phi}
    \right)_o.
\end{equation}
The expression in parentheses is precisely the derivative of $F$ at fixed $\Omega_o$. Therefore,
\begin{equation}
    \left.\partial_i V\right|_{E,L;o}
    =
    -\dot t_o^{\,2}
    \left.\partial_iF\right|_{\Omega_o;o}.
\end{equation}
Since $\dot t_o\neq0$, it follows that
\begin{equation}
    \left.\partial_iV\right|_\gamma=0
    \quad\Longleftrightarrow\quad
    \left.\partial_iF\right|_\gamma=0 ,
\end{equation}
with the differentiation prescriptions specified above.

In summary, the effective-potential conditions
\begin{equation}
    V=0,
    \qquad
    \partial_iV=0,
\end{equation}
are equivalent, on the circular null orbit, to
\begin{equation}
    F=0,
    \qquad
    \partial_iF=0 .
\end{equation}
For an equatorially reflection-symmetric geometry,
$\partial_\theta F=0$ is automatically satisfied at
$\theta=\pi/2$, so the nontrivial circular-orbit conditions reduce to
\begin{equation}
    F(r_o,\pi/2)=0,
    \qquad
    F_{,r}(r_o,\pi/2)=0 .
\end{equation}
The derivatives of $F$ are taken at fixed $\Omega_o$.

\section{Curvature expression for the Penrose-limit matrix}
\label{app:curvature-profile}

In this appendix, we derive the relation between the quadratic transverse metric coefficient and the Riemann curvature tensor.
We work in the null Fermi coordinates introduced in Sec.~\ref{sec:geometry}, for which the metric satisfies Eq.~\eqref{eq:adapted-normalization} and $\partial_CG_{AB}\big|_\gamma=0$.
The vanishing first derivatives imply
\begin{equation}
\Gamma^A{}_{BC}\big|_\gamma=0.
\end{equation}
Consequently, the Riemann tensor can be expressed along the reference orbit entirely in terms of second derivatives of the metric
\begin{equation}
R_{\alpha\beta\zeta\delta}\big|_\gamma
=\frac12\Big(
G_{\alpha\delta,\beta\zeta}
+G_{\beta\zeta,\alpha\delta}\\
-G_{\alpha\zeta,\beta\delta}
-G_{\beta\delta,\alpha\zeta}
\Big)\bigg|_\gamma.
\label{eq:app-riemann-expansion}
\end{equation}

We consider the component with indices
$(\alpha,\beta,\zeta,\delta)=(U,i,U,j)$:
\begin{equation}
R_{UiUj}\big|_\gamma
=\frac12\Big(
G_{Uj,iU}
+G_{iU,Uj}\\
-G_{UU,ij}
-G_{ij,UU}
\Big)\bigg|_\gamma.
\label{eq:app-riemann-transverse}
\end{equation}
The first two terms vanish because
$G_{Ui,j}|_\gamma=0$ holds at every
point along the reference geodesic
\begin{equation}
G_{Uj,iU}\big|_\gamma
=
G_{iU,Uj}\big|_\gamma
=0.
\end{equation}
Furthermore, the null-frame normalisation implies
\begin{equation}
G_{ij}\big|_\gamma=\delta_{ij}.
\end{equation}
Since this relation holds along the entire reference geodesic, we have
\begin{equation}
G_{ij,UU}\big|_\gamma=0.
\end{equation}
Equation~\eqref{eq:app-riemann-transverse}
thus reduces to
\begin{equation}
R_{UiUj}\big|_\gamma
=
-\frac12G_{UU,ij}\big|_\gamma.
\end{equation}
Using the definition of the transverse matrix
in Eq.~\eqref{eq:A-local-definition}, we obtain
\begin{equation}
A_{ij}=-R_{UiUj}\big|_\gamma.
\label{eq:app-A-riemann}
\end{equation}
This identity follows directly from the locally inertial properties of the adapted coordinates and does not require their explicit transformation from the original stationary coordinates.

%
%
%

\subsection{Derivation of the transverse curvature from the Hessian of $F$}

We now express the curvature components $R_{UiUj}$ in terms of the scalar $F$, using the properties of the stationary, axisymmetric metric introduced in the main text.
Recall the Killing vector $K$ and its squared norm $F$ defined in Eqs.~\eqref{eq:K-def} and \eqref{eq:F}, respectively, where $\Omega_o$ is held fixed under differentiation.
The nonzero components of $K_\mu$ are
\begin{equation}
K_t=g_{tt}+\Omega_o g_{t\phi},
\qquad
K_\phi=g_{t\phi}+\Omega_o g_{\phi\phi}.
\end{equation}
Using the Killing equation and the commutator of covariant derivatives, one obtains the curvature identity
\begin{equation}
R_{a\mu b\nu}K^\mu K^\nu
=
-\frac12\nabla_a\nabla_b F
+
(\nabla_aK^\mu)(\nabla_bK_\mu).
\end{equation}
%
Using Eq.~\eqref{eq:k-alpha} and projecting onto the transverse directions in null Fermi coordinates, we obtain
\begin{equation}
R_{UiUj}\big|_\gamma
=
-\frac{\alpha^2}{2}
\nabla_i\nabla_j F\big|_\gamma
+
\alpha^2
(\nabla_iK^\mu)(\nabla_jK_\mu)\big|_\gamma.
\label{eq:app-curvature-F}
\end{equation}

We now show that the second term vanishes for our reference circular null orbit.
For this calculation, we return to the original metric coordinates and use indices $a,b\in\{r,\theta\}$ and $A,B\in\{t,\phi\}$. Our metric is independent of $t$ and $\phi$ and satisfies $g_{aA}=0$.
The covariant derivative of $K_B$ is
\begin{align}
\nabla_aK_B
&=\partial_aK_B-\Gamma^C{}_{aB}K_C
\\
&=\partial_aK_B
-\frac12 g^{CD}(\partial_a g_{DB})K_C
\\
&=\partial_aK_B
-\frac12(\partial_a g_{BD})K^D
\\
&=\frac12\partial_aK_B,
\end{align}
where we used $K_B=g_{BD}K^D$ and the fact that $K^D=(1,\Omega_o)$ has constant components.
The same metric assumptions give $\nabla_aK_b=0$.
Therefore, defining $Q_{ab}:=(\nabla_aK^\mu)(\nabla_bK_\mu)$, we find
\begin{equation}
Q_{ab}
=
\frac14 g^{AB}
(\partial_aK_A)(\partial_bK_B).
\end{equation}
The inverse of the $(t,\phi)$ metric block is
\begin{equation}
g^{AB}
=
\frac{1}{D}
\begin{pmatrix}
g_{\phi\phi} & -g_{t\phi}\\
-g_{t\phi} & g_{tt}
\end{pmatrix},
\qquad
D=g_{tt}g_{\phi\phi}-g_{t\phi}^2.
\end{equation}
Consequently,
\begin{align}
4D Q_{ab}
={}&
g_{\phi\phi}
(\partial_aK_t)(\partial_bK_t)
\nonumber\\
&-g_{t\phi}
\left[
(\partial_aK_t)(\partial_bK_\phi)
+
(\partial_aK_\phi)(\partial_bK_t)
\right]
\nonumber\\
&+g_{tt}
(\partial_aK_\phi)(\partial_bK_\phi).
\end{align}

We now use the circular null-orbit conditions given in Eqs.~\eqref{eq:null} and \eqref{eq:geodesic-conditions}.
Since $F=K_t+\Omega_oK_\phi$, the first-derivative conditions imply
\begin{equation}
\partial_aK_t\big|_\gamma
=
-\Omega_o\partial_aK_\phi\big|_\gamma.
\end{equation}
Substituting this relation into the expression for
$Q_{ab}$ gives
\begin{align}
4D Q_{ab}\big|_\gamma
={}&
(\partial_aK_\phi)(\partial_bK_\phi)
\nonumber\\
&\times
\left(
g_{tt}
+2\Omega_o g_{t\phi}
+\Omega_o^2g_{\phi\phi}
\right)\bigg|_\gamma.
\end{align}
The expression in parentheses is precisely $F$. Hence, provided $D\neq0$ at the reference orbit,
\begin{equation}
Q_{ab}\big|_\gamma
=
\left.
\frac{F}{4D}
(\partial_aK_\phi)(\partial_bK_\phi)
\right|_\gamma
=0.
\end{equation}
It follows that\footnote{The transverse null Fermi frame is chosen along the normalised radial and polar directions, up to possible additions proportional to the null tangent. Such additions do not contribute because $\nabla_KK_\mu=-\frac12\nabla_\mu F=0$ on the reference orbit.}
\begin{equation}
(\nabla_iK^\mu)(\nabla_jK_\mu)\big|_\gamma
=0.
\end{equation}
Equation~\eqref{eq:app-curvature-F} therefore reduces to
\begin{equation}
R_{UiUj}\big|_\gamma
=
-\frac{\alpha^2}{2}
\nabla_i\nabla_j F\big|_\gamma.
\end{equation}
Finally, since the Christoffel symbols vanish along the reference geodesic in null Fermi coordinates, we have
\begin{equation}
\nabla_i\nabla_jF\big|_\gamma
=
\frac{\partial^2F}
{\partial X^i\partial X^j}\bigg|_\gamma.
\end{equation}
Consequently,
\begin{equation}
R_{UiUj}\big|_\gamma
=
-\frac{\alpha^2}{2}
\frac{\partial^2F}
{\partial X^i\partial X^j}\bigg|_\gamma.
\label{eq:app-curvature-hessian}
\end{equation}
This establishes the relation between the curvature projection and the Hessian of $F$ used in the main text.

\section{Parallel transport of the transverse frame}
\label{app:parallel-transport}

Here we derive the relation between the parallel-transported frame along the reference equatorial circular null geodesic and the frame associated with the original radial and polar coordinates.
In the adapted locally inertial coordinates $(U,V,X^1,X^2)$, the transverse coordinate basis vectors satisfy
\begin{equation}
\nabla_k e_i=0,
\end{equation}
where $k=\partial_U$ and the connection coefficients vanish along the reference geodesic. This is a consequence of the construction $\partial_c G_{AB} |_\gamma =0$ in the local coordinates.
We now construct these vectors explicitly in the coordinates $(t,r,\theta,\phi)$. 

\subsection{Normalised radial direction}

Consider the normalised radial coordinate vector
\begin{equation}
\hat e_r^\mu
=
\frac{\delta^\mu_r}{\sqrt{g_{rr}}}.
\end{equation}
Using the reference null tangent given in Eq.~\eqref{eq:k-alpha}, the covariant derivative of the radial vector along the reference orbit is
\begin{equation}
\nabla_k\hat e_r^\mu
=
k^\nu\partial_\nu\hat e_r^\mu
+
\Gamma^\mu{}_{\nu\rho}
k^\nu\hat e_r^\rho.
\end{equation}
Since the metric is stationary and axisymmetric, and the reference orbit has constant $r$ and $\theta$, the ordinary derivative vanishes
\begin{equation}
k^\nu\partial_\nu\hat e_r^\mu=0.
\end{equation}
Consequently,
\begin{equation}
\nabla_k\hat e_r^\mu
=
\frac{\alpha}{\sqrt{g_{rr}}}
\left(
\Gamma^\mu{}_{tr}
+\Omega_o\Gamma^\mu{}_{\phi r}
\right).
\end{equation}

In the original coordinates, $\Gamma^\mu_{\nu \phi}|o$ is not necessarily $0$.
For the block-diagonal metric considered here, the only potentially nonzero components of this expression lie in the $(t,\phi)$ subspace. Using indices $A,B\in\{t,\phi\}$, we obtain
\begin{equation}
\nabla_k\hat e_r^A
=
\frac{\alpha}{2\sqrt{g_{rr}}}
g^{AB}\partial_rK_B,
\end{equation}
where
\begin{equation}
K_B=g_{BC}K^C.
\end{equation}
On the reference circular null orbit, Eqs.~\eqref{eq:null} and \eqref{eq:geodesic-conditions} imply
\begin{equation}
K_t=-\Omega_o K_\phi,
\qquad
\partial_rK_t=-\Omega_o\partial_rK_\phi.
\end{equation}
Hence, assuming $K_\phi\neq0$,
\begin{equation}
\partial_rK_A
=
\frac{\partial_rK_\phi}{K_\phi}K_A
\end{equation}
on the reference orbit.
Substituting this relation and using $g^{AB}K_B=K^A$, we find
\begin{equation}
\nabla_k\hat e_r^\mu
=
\beta_r k^\mu,
\label{eq:radial-screen-transport}
\end{equation}
where
\begin{equation}
\beta_r=
\left.
\frac{\partial_rK_\phi}
{2\sqrt{g_{rr}}K_\phi}
\right|_\gamma.
\label{eq:beta-r}
\end{equation}
Thus the normalised radial coordinate vector is generally not strictly parallel transported. Its covariant derivative, however, is entirely proportional to the reference null tangent.

Since $\beta_r$ is constant along the stationary circular orbit, we define
\begin{equation}
e_1^\mu(U)
=
\hat e_r^\mu(U)
-
\beta_r(U-U_0)k^\mu(U).
\label{eq:parallel-radial}
\end{equation}
Differentiating along the orbit gives
\begin{align}
\nabla_k e_1^\mu
={}&
\nabla_k\hat e_r^\mu
-\beta_r k^\mu
-\beta_r(U-U_0)\nabla_k k^\mu.
\end{align}
Because $U$ is an affine parameter, $\nabla_k k^\mu=0$. Together with Eq.~\eqref{eq:radial-screen-transport}, this yields
\begin{equation}
\nabla_k e_1^\mu=0\,,
\end{equation}
keeping the basis vector $e_1^\mu$ parallel transported. 

\subsection{Normalised polar direction}

Next consider
\begin{equation}
\hat e_\theta^\mu
=
\frac{\delta^\mu_\theta}
{\sqrt{g_{\theta\theta}}}.
\end{equation}
As in the radial case, stationarity and axisymmetry imply
\begin{equation}
k^\nu\partial_\nu\hat e_\theta^\mu=0.
\end{equation}
The potentially nonzero components of its covariant derivative are
\begin{equation}
\nabla_k\hat e_\theta^A
=
\frac{\alpha}{2\sqrt{g_{\theta\theta}}}
g^{AB}\partial_\theta K_B.
\end{equation}
Equatorial reflection symmetry implies
\begin{equation}
\left.
\partial_\theta g_{AB}
\right|_{\theta=\pi/2}=0.
\end{equation}
Therefore,
\begin{equation}
\partial_\theta K_B\big|_\gamma=0,
\end{equation}
and hence
\begin{equation}
\nabla_k\hat e_\theta^\mu=0.
\end{equation}
The normalised polar vector is thus already parallel transported along the reference
equatorial null orbit, and we may choose
\begin{equation}
e_2^\mu(U)=\hat e_\theta^\mu(U).
\label{eq:parallel-polar}
\end{equation}

\subsection{Transverse projections}

The resulting transverse vectors satisfy
\begin{equation}
\nabla_k e_i^\mu=0,
\qquad
g_{\mu\nu}e_i^\mu e_j^\nu=\delta_{ij},
\qquad
g_{\mu\nu}k^\mu e_i^\nu=0.
\end{equation}
The correction to $e_1^\mu$ is proportional to the null tangent. Since the reference orbit has constant radial and polar coordinates,
\begin{equation}
k^r=k^\theta=0.
\end{equation}
It follows that
\begin{equation}
\begin{aligned}
e_1^r &= \frac{1}{\sqrt{g_{rr}}},
& e_1^\theta &= 0,\\
e_2^r &= 0,
& e_2^\theta &= \frac{1}{\sqrt{g_{\theta\theta}}}.
\end{aligned}
\label{eq:parallel-projections}
\end{equation}
Therefore, the parallel-transported transverse frame has the same projections onto the $(r,\theta)$ plane as the normalised radial and polar coordinate directions.
These are precisely the projections entering the transverse Hessian of $F$ in the main text.

The null-direction correction also leaves the curvature projection invariant because of the algebraic symmetries of the Riemann tensor
\begin{equation}
R(e_i,k,e_j,k)
=
R(\hat e_i,k,\hat e_j,k),
\end{equation}
where
$\hat e_1=\hat e_r$ and
$\hat e_2=\hat e_\theta$.
Thus the normalised radial--polar projections used to evaluate the Penrose-limit matrix are consistent with a strictly parallel-transported transverse frame.

\section{Sign conventions for the mode numbers and momenta}
\label{app:null-momentum}

\subsection{Azimuthal mode number and orbital orientation}
\label{app:azimuthal-orientation}

Here we clarify the relation between the sign of the azimuthal mode number $m$ and the orientation of the reference circular null orbit. 
In the original stationary and axisymmetric spacetime, we consider a scalar perturbation with the dependence
\begin{equation}
    \Psi(t,r,\theta,\phi)
    =
    e^{-i\omega t+im\phi}
    \psi(r,\theta).
\end{equation}
For a damped quasinormal mode, we write the complex frequency as
\begin{equation}
    \omega=\omega_R-i\omega_I,
    \qquad \omega_I>0.
\end{equation}
The temporal and azimuthal dependence of the perturbation can then be expressed as
\begin{equation}
    e^{-i\omega t+im\phi}
    =
    e^{-\omega_I t}
    e^{i(m\phi-\omega_R t)}.
\end{equation}
%
At fixed $r$ and $\theta$, the phase of the
oscillatory factor is given by
\begin{equation}
    S(t,\phi)=m\phi-\omega_R t.
\end{equation}
%
Following a point of constant phase, we obtain
\begin{equation}
    \frac{dS}{dt}
    =
    m\frac{d\phi}{dt}-\omega_R
    =
    0.
\end{equation}
Therefore, for $m\neq 0$, the azimuthal angular phase velocity is
\begin{equation}
    \Omega_{\mathrm{ph}}
    :=
    \frac{d\phi}{dt}
    =
    \frac{\omega_R}{m}.
    \label{eq:azimuthal-phase-velocity}
\end{equation}
We choose the orientation of the azimuthal coordinate such that the black hole rotates in the positive $\phi$ direction. Restricting ourselves to the positive-frequency branch, $\omega_R>0$, we have
\begin{equation}
    \begin{cases}
        m>0
        &\Longrightarrow
        \Omega_{\mathrm{ph}}>0,\\[2mm]
        m<0
        &\Longrightarrow
        \Omega_{\mathrm{ph}}<0.
    \end{cases}
\end{equation}
%

Although $\Omega_{\mathrm{ph}}$ and $\Omega_o$ are generally
distinct, Eq.~\eqref{eq:qnm-main} gives
\begin{equation}
    \Omega_{\mathrm{ph}}
    \simeq
    \Omega_o+
    \frac{\ell-|m|+\frac12}{m}\nu_p.
\end{equation}
In the near-equatorial eikonal regime, the polar contribution is subleading relative to the orbital contribution, such that
\begin{equation}
    \Omega_{\mathrm{ph}}
    =
    \frac{\omega_R}{m}
    \simeq
    \Omega_o.
\end{equation}
Consequently, although $\Omega_{\mathrm{ph}}$ and $\Omega_o$ are generally distinct, they have the same sign within this approximation.
This convention is consistent with the geometrical interpretation of Kerr quasinormal modes by Yang et al.~Ref.~\cite{YangEtAl2012}, where the correspondence between the wave parameters and the conserved quantities of the null geodesic is established through $E=\omega_R$ and $L_z=m$.

For the orbital branches considered in this work, we therefore identify $m>0$  as the prograde branch and $m<0$  as the retrograde branch.
With this convention, both orbital branches satisfy
\begin{equation}
    m\Omega_o>0.
\end{equation}
%
The above identification therefore depends on both the chosen orientation of the azimuthal coordinate and the restriction to the positive-frequency branch.

\subsection{Choice of positive null momentum}

Using the local coordinate expansion \eqref{eq:local-coordinate-expansion}, together with the Penrose scaling \eqref{eq:penrose-scaling} and the longitudinal coordinate freedom \eqref{eq:penrose-longitudinal-freedom}, we expand
\begin{align}
    x^\mu_\gamma(U)
    &=
    x^\mu_\gamma
    (\mathcal{U}+\epsilon^2\sigma\mathcal{V})
    \nonumber\\
    &=
    x^\mu_\gamma(\mathcal{U})
    +\epsilon^2\sigma\mathcal{V}k^\mu
    +\mathcal{O}(\epsilon^4).
\end{align}
Consequently, the local coordinate expansion of a point close to the orbit seen in Eq.~\eqref{eq:local-coordinate-expansion} takes the form
\begin{equation}
    x^\mu
    =
    x^\mu_\gamma(\mathcal{U})
    +
    \epsilon^2\mathcal{V}
    (n^\mu+\sigma k^\mu)
    +
    \epsilon\mathcal{X}^i e_i^\mu
    +\cdots.
    \label{eq:coordinate-freedom}
\end{equation}
Using Eqs.~\eqref{eq:k-alpha} and \eqref{eq:orbit-coordinate-relation}, we obtain, at $\mathcal{X}^i=0$,
\begin{align}
    t-t_0
    &=
    \alpha\mathcal{U}
    +\epsilon^2\mathcal{V}
    (n^t+\alpha\sigma)
    +\mathcal{O}(\epsilon^4),
    \\
    \phi-\phi_0
    &=
    \alpha\Omega_o\mathcal{U}
    +\epsilon^2\mathcal{V}
    (n^\phi+\alpha\Omega_o\sigma)
    +\mathcal{O}(\epsilon^4).
\end{align}
Substituting these expressions into the stationary phase $S=-\omega t+m\phi$ and comparing with the phase in Eq.~\eqref{eq:wave-ansatz}, we obtain
\begin{equation}
    p
    =
    \epsilon^2
    \left[
        -\omega(n^t+\alpha\sigma)
        +
        m(n^\phi+\alpha\Omega_o\sigma)
    \right].
    \label{eq:null-momentum-general}
\end{equation}

Since $\omega$ is generally complex, to 
make $p$ real, we set 
\begin{equation}
    \sigma=-\frac{n^t}{\alpha}
\end{equation}
following Ref.~\cite{Yoo}.
Consequently, Eq.~\eqref{eq:null-momentum-general} reduces to
\begin{equation}
    p
    =
    \epsilon^2 m
    \left(n^\phi-\Omega_o n^t\right).
\end{equation}
Using the conserved quantities introduced in Appendix~\ref{app:V-F-equivalence}, the null condition $k^\mu k_\mu=0$ implies $E=\Omega_o L$.
Using the null-frame normalisation condition $k_\mu n^\mu=1$ in Eq.~\eqref{eq:null-frame-normalization}, we obtain
\begin{equation}
    -En^t+Ln^\phi
    =
    L(n^\phi-\Omega_o n^t)=1.
\end{equation}
Therefore,
\begin{equation}
    p
    =
    \epsilon^2\frac{m}{L}
    =
    \epsilon^2\frac{m\Omega_o}{E}.
    \label{eq:null-momentum-final}
\end{equation}
For the positive-energy reference null geodesics considered here, $E>0$. The co-rotating modes correspond to $m>0$ and $\Omega_o>0$, whereas the counter-rotating modes correspond to $m<0$ and $\Omega_o<0$.
Therefore, in both cases,
\begin{equation}
    m\Omega_o>0
    \quad\Longrightarrow\quad
    p>0.
\end{equation}
This motivates the choice of real and positive longitudinal momentum in Sec.~\ref{sec:eikonal-qnm}.

\section{Other examples}
\label{app:examp}

In this appendix, we apply the same procedure as in Sec.~\ref{sec:applications} to three additional rotating black hole geometries: Bardeen, Hayward, and Kiselev. These examples illustrate the dependence of the local QNM frequencies on different choices of the mass
function $\mathcal M (r)$ in Eq.~\eqref{eq:mass-function-metric}.

\subsection{Rotating Bardeen example}

\begin{figure}[htbp]
    \centering
    \includegraphics[width=\textwidth]
    {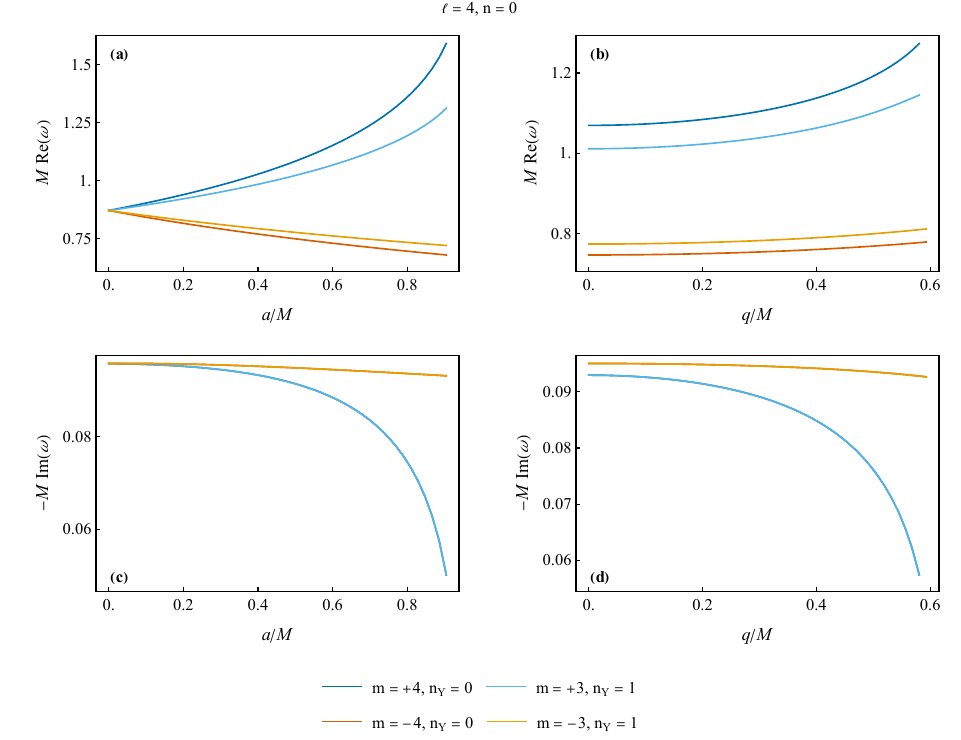}
    \caption{
        Quasinormal mode frequencies of the rotating
        Bardeen black hole for $\ell=4$ and $n=0$.
        The upper and lower panels show the real part
        of the frequency and the damping rate, respectively.
        The left column shows the dependence on $a/M$
        at fixed $q/M=0.2$, while the right column shows
        the dependence on $q/M$ at fixed $a/M=0.5$.
        Blue and orange curves correspond to prograde
        and retrograde modes, respectively, with stable
        transverse excitation numbers $n_Y=0$ and $n_Y=1$.
        The damping rates are independent of $n_Y$
        within the local approximation, resulting in
        overlapping curves for each orbital branch.
    }
    \label{fig:bardeen_qnm}
\end{figure}

As a non-vacuum example, we consider the rotating Bardeen geometry \cite{Bardeen1968,BambiModesto2013}, characterised by the mass function
\begin{equation}
 \mathcal M(r;q)
 =
 M\left(\frac{r^2}{r^2+q^2}\right)^{3/2}.
\label{eq:bardeen-mass}
\end{equation}
%
%
%
Figure~\ref{fig:bardeen_qnm} shows the dependence of the QNM frequencies on the spin parameter $a/M$ and the deformation parameter $q/M$.
As the spin increases, the real frequencies of the prograde modes increase, whereas those of the retrograde modes decrease. Increasing $q/M$ at fixed spin leads to an increase in the real frequencies of both branches.
The damping rates exhibit a stronger dependence on both parameters for prograde modes than for retrograde modes over the parameter ranges considered. Furthermore, while the real frequencies depend on the stable transverse excitation number $n_Y$, the damping rates are independent of $n_Y$ within the local approximation.


\subsection{Rotating Hayward example}

As another non-vacuum example, we consider the rotating Hayward geometry \cite{Hayward2006,BambiModesto2013}, with
\begin{equation}
 \mathcal M(r;q)
 =
 M \frac{r^3}{r^3+q^3}.
 \label{eq:hayward-mass}
\end{equation}
%
 %
%
\begin{figure}[htbp]
    \centering
    \includegraphics[width=\textwidth]
    {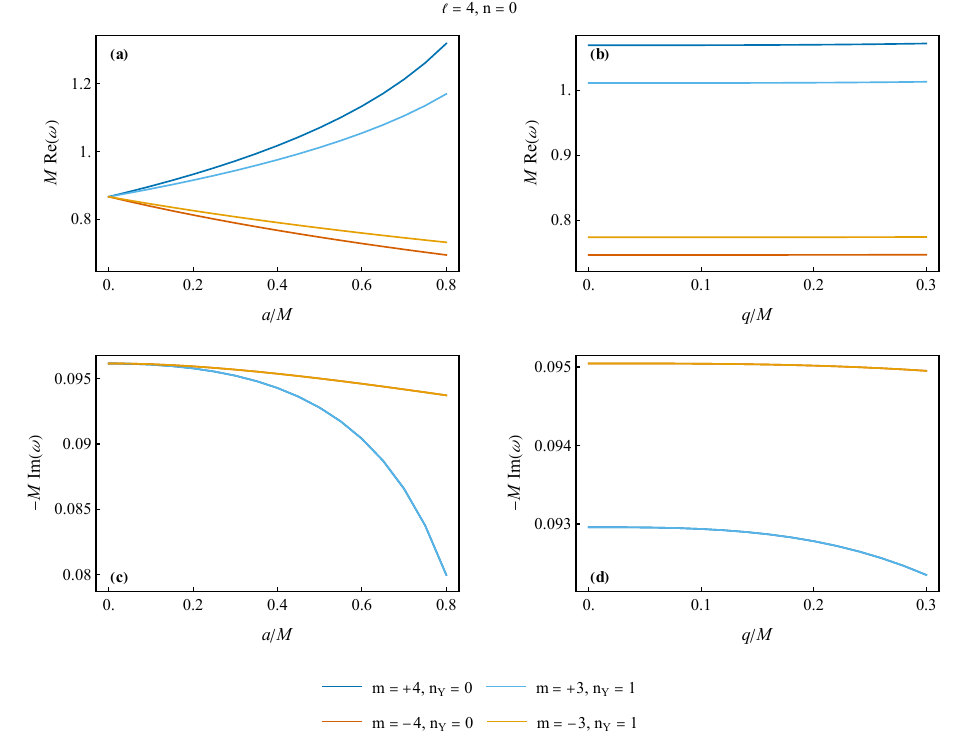}
    \caption{
        Quasinormal mode frequencies of the rotating
        Hayward black hole for $\ell=4$ and $n=0$.
        The upper and lower panels show the real part of the frequency and the damping rate, respectively.
        The left column shows the dependence on $a/M$ at fixed $q/M=0.2$, while the right column shows the dependence on $q/M$ at fixed $a/M=0.5$.
        Blue and orange curves correspond to prograde and retrograde modes, respectively, with stable transverse excitation numbers $n_Y=0$ and $n_Y=1$.
        The damping rates are independent of $n_Y$ within the local approximation, resulting in overlapping curves for each orbital branch.
    }
    \label{fig:hayward_qnm}
\end{figure}
Figure~\ref{fig:hayward_qnm} shows the dependence of the QNM frequencies on the spin parameter $a/M$ and the deformation parameter $q/M$.
Similarly to the Bardeen geometry, increasing the spin leads to an increase in the real frequencies of prograde modes and a decrease in those of retrograde modes. The damping rates decrease with increasing spin, with a more pronounced reduction for the prograde branch.
In contrast to the Bardeen example, the real frequencies exhibit only a weak dependence on $q/M$ over the parameter range considered. The damping rates also decrease with increasing $q/M$, with the prograde branch showing a stronger dependence on the deformation parameter.
As in the Bardeen case, the damping rates are independent of the stable transverse excitation number $n_Y$ within the local approximation.
The weaker dependence on $q/M$ near the Kerr limit is consistent with the different leading-order corrections to the mass functions of the two geometries. While the Bardeen mass function \eqref{eq:bardeen-mass} deviates from its Kerr value at order $q^2$, the Hayward mass function~\eqref{eq:hayward-mass} deviates at order $q^3$.

\subsection{Rotating Kiselev example}

We next consider a rotating extension of the Kiselev geometry \cite{Kiselev2003,Ghosh2016}, described by
\begin{equation}
 \mathcal M(r;k,w_q)
 =
 M + \frac{k}{2 \, r^{3 w_q}}.
 \label{eq:kiselev-mass}
\end{equation}
%
%
%
%
%
\begin{figure}[htbp]
    \centering
    \includegraphics[width=\textwidth]
    {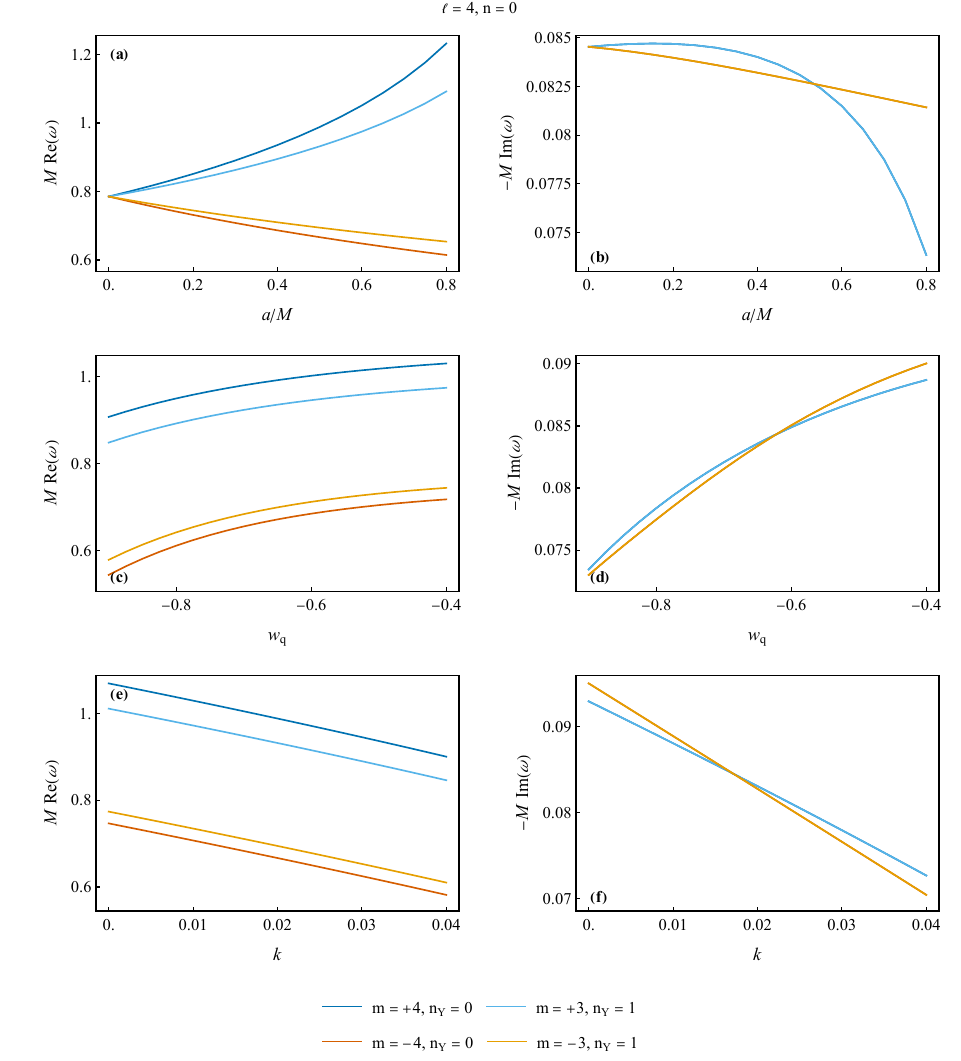}
    \caption{
        Quasinormal mode frequencies of the rotating Kiselev black hole for $\ell=4$ and $n=0$. The left and right columns show the real part of the frequency and the damping rate, respectively. The rows from top to bottom show the dependence on $a/M$ at fixed $k=0.02$ and $w_q=-2/3$, on $w_q$ at fixed $a/M=0.5$ and $k=0.02$, and on $k$ at fixed $a/M=0.5$ and $w_q=-2/3$. Blue and orange curves correspond to prograde and retrograde modes, respectively. The damping rates are independent of $n_Y$ within the local approximation, resulting in overlapping curves for each orbital branch.
    }
    \label{fig:kiselev_qnm}
\end{figure}
Figure~\ref{fig:kiselev_qnm} shows the dependence of the QNM frequencies on the spin parameter $a/M$, the equation of state parameter $w_q$, and the deformation parameter $k$.
As in the Bardeen and Hayward geometries, increasing the spin leads to an increase in the real frequencies of prograde modes and a decrease in those of retrograde modes.
Increasing $w_q$ at fixed $a/M$ and $k$ leads to an increase in both the real frequencies and the damping rates of the two orbital branches. In contrast, increasing $k$ at fixed $a/M$ and $w_q$ reduces both quantities over the parameter range considered. 
An interesting feature of the Kiselev geometry is that the relative ordering of the prograde and retrograde damping rates changes as the parameters are varied.
Consequently, neither orbital branch is systematically more strongly damped than the other throughout the parameter ranges considered.

\end{document}